\documentclass[pdflatex,sn-mathphys-num]{sn-jnl}

\usepackage{graphicx}%
\usepackage{multirow}%
\usepackage{amsmath,amssymb,amsfonts}%
\usepackage{amsthm}%

\begin{document}

\title[Article Title]{Hybrid multi-objective optimization of low-thrust interplanetary trajectories via Sims-Flanagan transcription and an evolutionary algorithm}

\author[1, 2]{\fnm{B.~M.}
\sur{Burhani}}

\author[2]{\fnm{R.}\sur{Flores}}
\author[3]{\fnm{M.}\sur{Sanjurjo-Rivo}}
\author[4,2]{\fnm{S.}\sur{Biktimirov}}
\author[2,5]{\fnm{S.}\sur{Swei}}
\author[4]{\fnm{I.}\sur{Rudwan}}
\author[4]{\fnm{F.}\sur{Alnaqbi}}
\author[4]{\fnm{A.}\sur{Ivanov}}
\author*[2,6]{\fnm{E.}\sur{Fantino}}\email{elena.fantino@ku.ac.ae}

\affil[1]{\orgdiv{Department of Mechanical Engineering and Aviation}, \orgname{Karume Institute of Science and Technology}, \postcode{P.O. Box 467}, \state{Zanzibar}, \country{Tanzania}}

\affil[2]{\orgdiv{Department of Aerospace Engineering}, \orgname{Khalifa University of Science and Technology}, \city{Abu Dhabi}, \postcode{P.O. Box 127788}, \country{United Arab Emirates}}

\affil[3]{\orgdiv{Aerospace Engineering Department}, \orgname{Universidad Carlos III de Madrid}, \city{Madrid}, \postcode{28911 Legan\'es}, \country{Spain}}

\affil[4]{\orgdiv{Propulsion and Space Research Center}, \orgname{Technology Innovation Institute}, \city{Abu Dhabi}, \country{United Arab Emirates}}

\affil[5]{\orgdiv{Khalifa University Space Technology and Innovation Lab}, \orgname{Khalifa University of Science and Technology}, \postcode{P.O. Box 127788}, \city{Abu Dhabi}, \country{United Arab Emirates}}

\affil[6]{\orgdiv{Polar Research Center}, \orgname{Khalifa University of Science and Technology}, \postcode{P.O. Box 127788}, \city{Abu Dhabi}, \country{United Arab Emirates}}

\abstract{Multi-objective optimization of interplanetary trajectories with electric propulsion and gravity-assist maneuvers requires simultaneous determination of a continuous thrust profile and a discrete flyby sequence. Shape-based schemes are efficient, but struggle with complex mission scenarios. Higher-fidelity optimal control techniques improve accuracy at higher cost. This paper presents a two-step optimization framework. It combines the efficiency of Sims-Flanagan's transcription with the accuracy of direct methods. In the first step, a genetic algorithm determines flyby sequences and leg durations, while a gradient-based optimizer solves each leg independently. It generates a Pareto-front of near-optimal solutions. The second step refines select trajectories using Hermite-Simpson direct collocation, optimizing all legs simultaneously. The approach is validated with two challenging problems: 1) Rendezvous trajectory with the Ulysses probe, in a highly-inclined orbit. 2) Multiple-gravity-assist mission to Saturn. In both cases, the first step produces high-quality initial guesses, leading to robust convergence of the higher-fidelity solution.}


\maketitle

\section{Introduction}
\label{sec:intro}
Nowadays, electric propulsion (EP) is a well-established space technology. It offers significant advantages by reducing launch mass, increasing payload capacity, and extending spacecraft operational life due to its inherently lower propellant consumption compared with state-of-the-art chemical thrusters. Additionally, EP operates over extended periods, enabling gradual trajectory adjustments. As a result, it allows for wider launch windows and reduces sensitivity to injection errors. However, because of its low propellant mass flow rates and reliance on available electrical power, EP currently provides relatively modest thrust levels compared with chemical motors.

The performance of EP in deep-space missions has been demonstrated in several landmark projects, including NASA’s Deep Space 1 (DS1 \cite{Rayman2000}), ESA’s SMART-1 \cite{Racca2002}, and the Dawn mission to the asteroid Vesta and the dwarf planet Ceres \cite{Rayman2006}. Launched in 1998, DS1 was the first interplanetary spacecraft to use EP technology; it conducted a flyby of the asteroid Braille and successfully demonstrated the ability to achieve significant velocity changes with minimal fuel consumption. In 2003, ESA further validated EP by sending the SMART-1 spacecraft into lunar orbit using only 82 kg of propellant (22\% of its launch mass). Later, in 2007, the EP-powered Dawn probe achieved the complex goal of entering orbit around both Vesta and Ceres, two of the largest bodies in the main asteroid belt.

When combined with gravity assists (GAs), electric propulsion can provide substantial benefits in terms of propellant savings and reduced time of flight, thereby enabling new possibilities for solar system exploration  \cite{Williams1997}. Transfer time and propellant mass fraction are the two primary metrics used to evaluate the performance of interplanetary trajectories. Consequently, significant effort has been devoted to developing design methodologies that optimize these parameters.

The conventional approach formulates trajectory design as an optimization problem, defined by objective functions and a set of constraints. This process involves selecting appropriate objectives, modeling the system dynamics and constraints, and choosing a suitable solution method \cite{Betts1998,Conway2012}. When GAs  are included, the problem becomes more complex due to additional design variables, such as the number of flybys, their sequence, and their geometric characteristics. Because flybys occur over relatively short time intervals compared with the overall mission duration, they are typically modeled as discrete events. Under the assumption of infinitesimal planetary spheres of influence (the zero-radius sphere of influence, ZRSI), GAs can be approximated as instantaneous changes in the spacecraft’s heliocentric velocity \cite{Olympio2008a, DTS2021}. Coupling these discrete events with the continuous low-thrust (LT) dynamics results in a hybrid optimal control problem (HOCP), which may require a mixed-integer programming formulation. In such cases, conventional optimal control techniques, such as direct methods, are often inefficient due to their limited ability to handle integer constraints \cite{Morante2021}.

General frameworks and mathematical formulations of HOCPs are discussed extensively in the literature (see, e.g., Buss et al. \cite{Buss2002} and Branicky et al. \cite{Branicky1998}), while specialized approaches tailored to space mission design have also been proposed (Ross \& D’Souza \cite{Ross2005},  Chilan \& Conway \cite{Chilan2013}). Nevertheless, mission design tools face several challenges. For example, adopting high-fidelity dynamical models (like those described in \cite{Flores2021}) during preliminary trajectory design can make the solution process computationally impractical \cite{Olympio2008,Whiffen2006}. Moreover, even when robust and efficient optimization techniques are employed, convergence typically depends on the availability of a sufficiently accurate initial guess \cite{Conway2010}.

For more than six decades, hybrid problems were not treated explicitly, as the sequence of planetary encounters was typically predetermined. Under this assumption, the trajectory design problem could be formulated as a multi-phase optimal control problem (MOCP), that is, an optimal control problem (OCP) with interior point constraints. An example of this approach is the Solar Electric Propulsion Trajectory Optimization Program \cite{Sauer1973}, which employs a nonlinear programming (NLP) framework to optimize low-thrust (LT) trajectories involving multiple gravity assists. Another example is the Gravity Assisted Low-Thrust Local Optimization Program (GALLOP \cite{McConaghy2003}), which combines the Sims–Flanagan (SF) direct transcription method \cite{Sims2000} with a gradient-based NLP solver. In a related study, the monotonic basin hopping (MBH) technique was used alongside SF transcription to address continuous-thrust problems within the MOCP formulation \cite{Yam2011}.

There have also been efforts to address the full HOCP. Some researchers have developed medium-fidelity tools—based on approximate dynamical models that balance accuracy and computational efficiency—capable of automatically identifying optimal flyby sequences. However, most of these methods have been designed for trajectories involving impulsive maneuvers \cite{Gad2011,Englander2012}. In this context, Englander \& Conway \cite{Englander2017}  developed a tool for LT trajectory design that tackles single-objective problems by combining two nested optimization processes. The outer loop employs a genetic algorithm to determine the flyby sequence, while the inner loop solves the corresponding MOCP using an MBH global search with Sims–Flanagan transcription. This approach was later extended to handle multi-objective optimization problems \cite{Englander2015} and to incorporate spacecraft system design considerations \cite{Englander2015a}. Although this methodology is effective in solving the HOCP, it is computationally demanding \cite{Englander2015}.

The two-level approach has been widely investigated using surrogate dynamical models within the inner loop, enabling lower-fidelity but faster evaluations for rapid and broad exploration of the solution space. This process provides suitable initial guesses for more advanced optimization methods \cite{Englander2012,Wall2009,Petropoulos2004,DePascale2006}. These approaches typically rely on simplified representations of LT trajectories—often based on shape-based techniques—combined with global search algorithms. Shape-based methods assume an analytical form for the trajectory, from which the corresponding thrust profile is derived. Examples include inverse polynomials \cite{Wall2009}, logarithmic spirals  \cite{Bacon1959,TSU1959, Roa2016, Roa2016b}, exponential sinusoids \cite{Petropoulos2004}, three-dimensional formulations using spherical coordinates \cite{Novak2011} or pseudo-equinoctial elements \cite{DePascale2006}, and finite Fourier series  \cite{Taheri2012}. However, such techniques are generally not robust and tend to fail when applied to more demanding scenarios, such as transfers to highly-inclined orbits or missions constrained by very low thrust levels resulting from limited power availability. In addition, solutions obtained from surrogate models may lack realism, as key constraints are often neglected. To address this limitation, some shape-based frameworks adopt a two-step strategy \cite{Morante2019}. In the first stage, a surrogate model is combined with an evolutionary algorithm to rapidly identify candidate LT interplanetary trajectories. In the second stage, the most promising solutions are refined using a higher-fidelity optimizer, where they serve as initial guesses for further improvement.

This work proposes an efficient and robust method to bridge the gap between computational speed and solution quality in the design of multi-objective LT interplanetary missions. Shape-based approaches emphasize speed but often struggle to handle complex constraints; as a result, the initial guesses they provide for high-fidelity optimization frequently fail to converge or yield suboptimal solutions. In contrast, methods based on SF transcription prioritize accuracy and robustness but are computationally expensive. These approaches typically optimize all trajectory legs simultaneously, consider the full set of candidate flyby bodies, and rely on costly global search techniques such as MBH. The algorithm proposed here adopts a two-level optimization strategy. In the outer loop, flyby bodies for each interplanetary leg are selected heuristically from a user-defined list to minimize total propellant consumption and mission duration. In the inner loop, each leg is optimized independently using an SF-based dynamical model, significantly reducing problem complexity. This simplification removes the need for MBH in generating initial guesses and improves computational efficiency. The resulting near-optimal solutions are then refined using a higher-fidelity direct method in which all trajectory legs are optimized simultaneously. This approach enables the rapid design of complex missions, including those involving encounters with celestial bodies on highly-inclined orbits and multi-flyby trajectories constrained by limited power availability.

This paper is organized as follows. Section~\ref{sec:model} describes the dynamical models for the spacecraft and the planets. Section~\ref{sec:HOCP}  formulates the HOCP. Section~\ref{sec:approach} presents the proposed solution method, whereas Sect.~\ref{sec:applications} illustrates two numerical examples: a rendezvous mission to the Ulysses spacecraft (high-inclination case) and a transfer to Saturn (multi-flyby case). Section~\ref{sec:conclusions} draws the conclusions.

\section{Dynamical models}
\label{sec:model}

\subsection{Spacecraft}
The continuous state $\textbf{x}$ of the spacecraft is defined by its position $\textbf{r}$, velocity $\textbf{v}$ and mass $m$, i.e., $\textbf{x} = [$\textbf{r}$ , $\textbf{v}$, m]$. The discrete state $q \in \{0,1,2\}$ determines the setting of the EP and the presence/absence of a flyby event. Here, ‘0’ and ‘1’ stand for coasting and powered phases of the interplanetary segments, respectively, while ‘2’ refers to the occurrence of GA maneuvers. The control vector $\textbf{u}$, the thrust of the motor, influences the continuous dynamics.

Assuming that the motion of the spacecraft is governed only by the gravitational attraction of the Sun and the engine thrust, the continuous dynamics can be described by the set of differential equations:

\begin{equation}
    \left\{ \begin{array}{lcl}
    \dot{\bf r} & = & {\bf v}\\
    \dot{\bf v} & = & \displaystyle -\frac{\mu}{r^3}{\bf r} + \frac{{\bf u}}{m}\\
    \dot{m} & = &  \displaystyle -\frac{F}{g_0I_{sp}}, \\
    \end{array} \right. 
    \label{eq:dynamical_model}
\end{equation}
where $\mu$ is the standard gravitational parameter, $r$ = $||\bf r||$ is the heliocentric distance of the spacecraft, $F = ||\bf u||$ is the thrust magnitude, $g_0$ = 9.81 m/s$^2$ and  $I_{sp}$ denotes specific impulse of the engine. The position and velocity are represented in a global Sun-centered ecliptic frame ($O$, $x$, $y$, $z$).  The thrust magnitude is null whenever $q=0$ .

\begin{figure}[hbt!]
    \centering
    \includegraphics[width=0.5\linewidth]{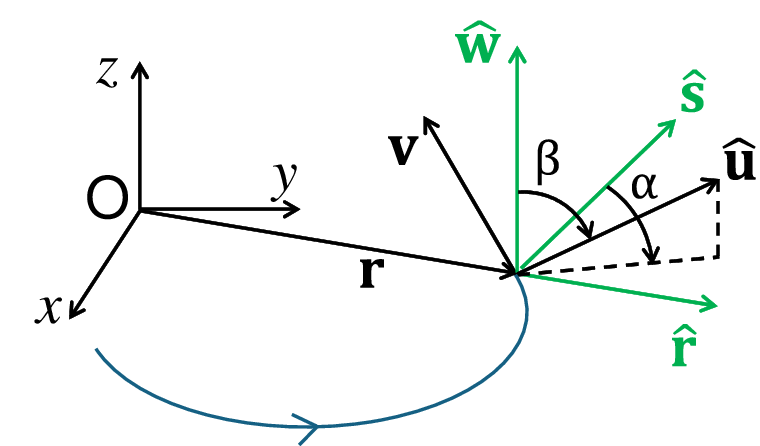}
    \caption{Thrust direction and associated thrust angles for the continuous dynamics}
    \label{fig:thrust_geom}
\end{figure}

The direction of thrust $\hat{\bf u}$ (hereafter, hats shall denote unit vectors) is defined by the angles $\{\alpha, \beta \}$ measured in a local reference frame with axes oriented along $\{ \hat{\bf r}, \hat{\bf s}, \hat{\bf w}\}$  (see Fig.~\ref{fig:thrust_geom}):

\begin{equation}
    \hat{\bf r} = \frac{\bf r}{||\bf r||}, \hspace{1cm} \hat{\bf w} = \frac{\bf r \times \bf v}{||\bf r \times \bf v||}, \hspace{1cm} \hat{\bf s} = \hat{\bf w}\times \hat{\bf r}.
\end{equation}
$\alpha$ is the angle between $\hat{\bf s}$ and the projection of $\hat{\bf u}$ over the $rs$ plane, while $\beta$ is the angle between $\hat{\bf w}$ and $\hat{\bf u}$. Hence, the thrust direction is computed as,

\begin{equation}
\label{eq:thrust_direction}
    \hat{\bf u} = \left(\sin \beta\sin \alpha\right) \hat{\bf r} + \left(\sin \beta \cos\alpha\right) \hat{\bf s} + \left(\cos\beta\right) \hat{\bf w}.
\end{equation}

\begin{figure}[hbt!]
    \centering
    \includegraphics[width=0.4\linewidth]{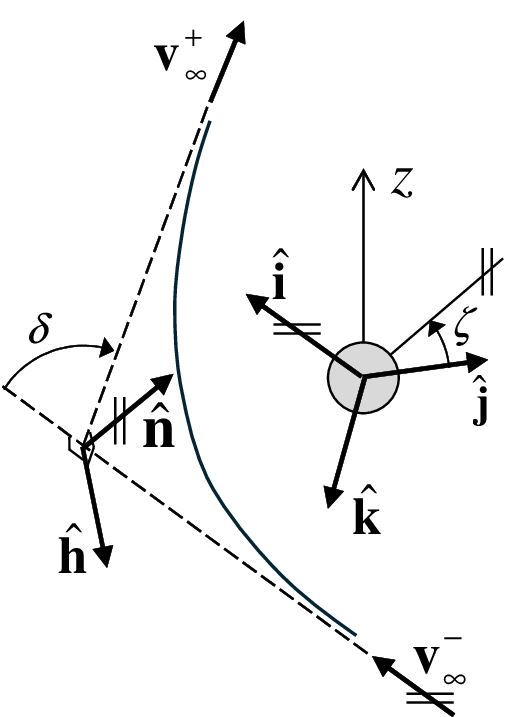}
    \caption{Flyby geometry}
    \label{fig:flyby_geom}
\end{figure}

The ZRSI approximation is adopted to model the planetary GAs. Accordingly, the heliocentric position of the spacecraft remains constant during the encounter. The flyby maneuver is considered unpowered. Hence, the spacecraft mass does not vary throughout the event. Figure~\ref{fig:flyby_geom} illustrates the geometry of the GA.

The inbound heliocentric and planetocentric velocities are denoted by $\textbf{v}^-$ and $\textbf{v}^-_{\infty}$, respectively, and are related as follows:

\begin{equation}
    \textbf{v}^-_{\infty} = \textbf{v}^- - \textbf{v}_b,
\end{equation}

\noindent where $\textbf{v}_b$ is the planet's heliocentric velocity.
The triad $\{\hat{\mathbf{i}}, \hat{\mathbf{j}}, \hat{\mathbf{k}}\}$ is introduced to compute the planetocentric hyperbola~\cite{Greenberg1988,Farnocchia2019}:

\begin{equation}
    \hat{\textbf{i}} = \frac{\bf{v}_\infty^-}{||\bf{v}_\infty^-||} , \hspace{0.5cm} \hat{\textbf{j}} = \frac{\hat{\textbf{i}}\times\hat{\textbf{z}}}{||\hat{\textbf{i}}\times\hat{\textbf{z}}||}, \hspace{0.5cm} \hat{\textbf{k}} = \hat{\textbf{i}}\times\hat{\textbf{j}},
    \label{eq:flyby_model2}
\end{equation}

\noindent where $\hat{\textbf{z}} = [0, 0, 1]^{\text{T}}$ is the normal to the ecliptic plane $xy$. The plane of the hyperbola is defined by the angle $\zeta$, measured from  $\hat{\mathbf{j}}$ to the nodal vector

\begin{equation}
    \hat{\mathbf{n}} = \frac{\hat{\mathbf{h}} \times \mathbf{v}_{\infty}^-}{||\hat{\mathbf{h}} \times \mathbf{v}_{\infty}^-||}.
\end{equation}

\noindent In the expression above, $\hat {\textbf{h}}$ denotes the direction of the angular momentum of the planetocentric velocity. The post-flyby velocity $\bf{v}^+$ is computed from:

\begin{equation}
    \left\{ \begin{array}{lcl}
        \mathbf{v}^+ &= &\mathbf{v}_\infty^+ + \textbf{v}_b, \\
    \mathbf{v}_\infty^+ &= &v_\infty(\cos{\delta} \; \hat{\textbf{i}} + \cos{\zeta}\sin{\delta}  \; \hat{\textbf{j}} + \sin{\zeta}\sin{\delta}  \; \hat{\textbf{k}}), \\
    \delta &= & \displaystyle 2\arcsin\left({\frac{1}{1+r_pv_\infty^2/\mu_b}}\right), \\
    \end{array} \right.
    \label{flyby_model}
\end{equation}

\noindent where $r_p$ is the pericenter radius and $\mu_b$ denotes the standard gravitational parameter of the planet. The outbound relative velocity $\bf{v}_\infty^+$ forms an angle $\delta$ with $\bf{v}_\infty^-$, and has the same magnitude, known as the hyperbolic excess speed $v_\infty$. 

\subsection{Planets}
The 3D positions and velocities of the planets are obtained through NASAs SPICE (Spacecraft, Planet, Instrument, C-matrix, and Events) toolkit developed by the Navigation and Ancillary Information Facility (NAIF) of the Jet Propulsion Laboratory (JPL). Specifically, planetary ephemerides are retrieved from the JPL DE430 ephemeris kernel provided in SPK (Spacecraft and Planet Kernel) format \cite{NAIF-SPICE}. The DE430 ephemerides are generated through high-precision numerical integration of the Sun-centered equations of motion using observational data (e.g., spacecraft tracking, radar ranging, and lunar laser ranging measurements). Compared to simplified analytical models, DE430 provides highly accurate planetary state information (spanning from 1550 to 2650), suitable for interplanetary mission analysis and trajectory optimization. The SPICE kernels store planetary ephemerides using piecewise Chebyshev polynomial representations over finite time intervals rather than storing data at every instant. When the state of a planet is requested at a specific epoch, the SPICE toolkit automatically evaluates the appropriate interpolation polynomials to reconstruct the corresponding position and velocity vectors. This approach significantly reduces storage requirements while maintaining excellent numerical accuracy \cite{folkner2014de430}.

\section{Hybrid optimal control problem formulation}
\label{sec:HOCP}
This study adopts the mathematical framework implemented in \cite{Morante2019}, which is derived from Buss et al. \cite{Buss2002}. The trajectory consists of $N$ legs connected by discrete flyby events at transition times $t_j$ $(j = \{1, 2, ... , N-1\})$. These transitions are represented by discontinuity surfaces $s_j = 0$  (Fig.~\ref{fig:HOCP_geom}). The time evolution of the state vector is given by:
\begin{figure}
    \centering
    \includegraphics[width=0.8\linewidth]{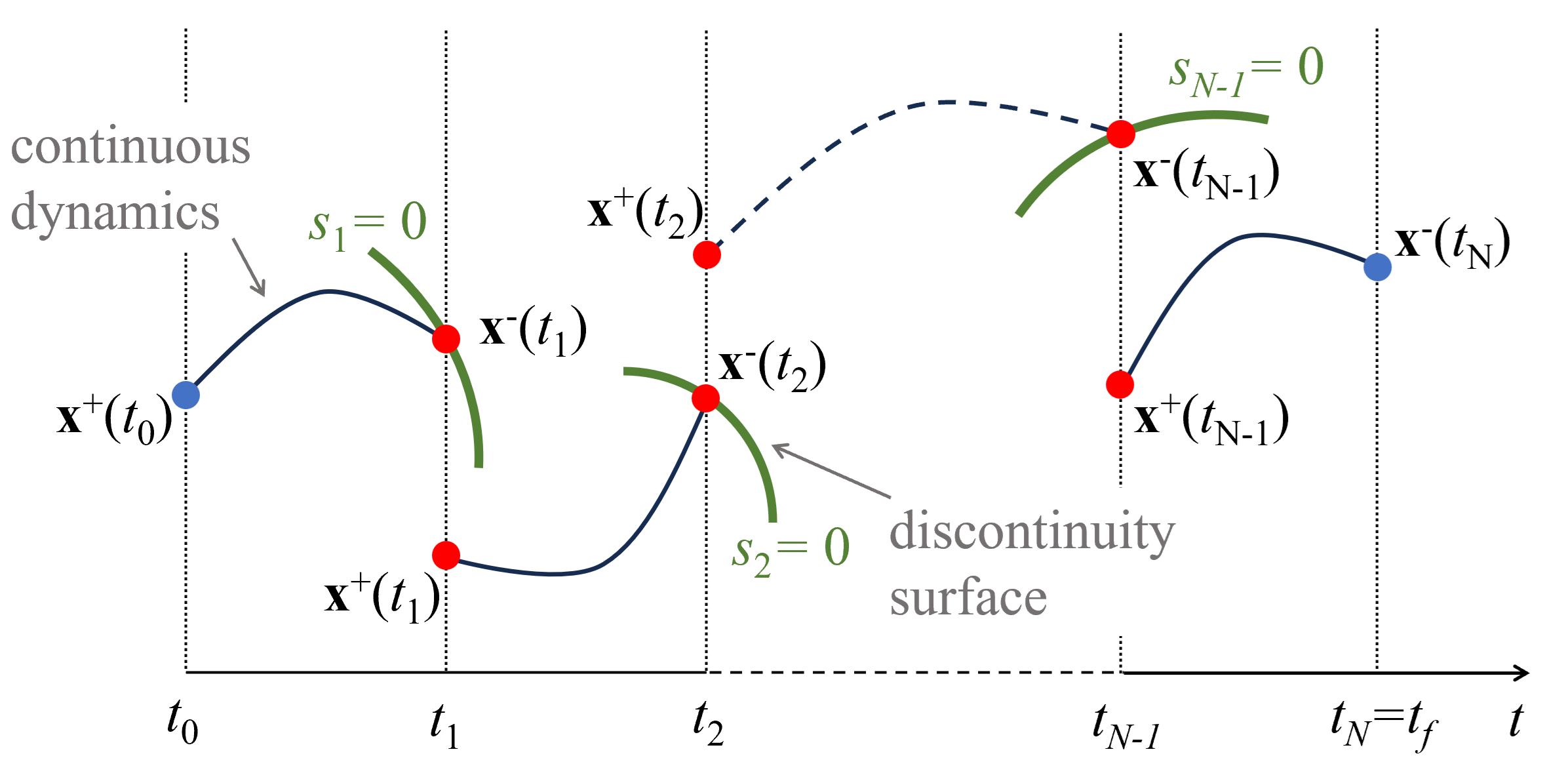}
    \caption{Sketch of a hybrid dynamical system}
    \label{fig:HOCP_geom}
\end{figure}
\begin{equation}
    \left\{ \begin{array}{lcl}
    \dot{\bf x} & = & f(\textbf{x}, q, \textbf{u}, t) \hspace{2.2cm} \text{if} \;  s_j(\textbf{x}, q, \textbf{u}, t) \neq 0\\
    \left[\textbf{x}^+(t_j), q^+(t_j)\right] & = & \phi_j(\textbf{x}^-(t_j), q^-(t_j), \textbf{u}, t_j) \hspace{0.3cm} \text{otherwise}.\\ 
    \end{array} \right. 
    \label{eq:HOCP_model}
\end{equation}
The function  $f$ (Eq. \ref{eq:dynamical_model}) governs the continuous dynamics, while $\phi_j$ are transition map functions describing the discontinuous behavior characterized by the flybys (Eq. \ref{flyby_model}). In Eq.~\ref{eq:HOCP_model}, $\textbf{x}^-$ and $q^-$ represent the continuous and discrete states just before a GA maneuver at $t= t_j$, while $\textbf{x}^+$ and $q^+$ are the states immediately after. 

The HOCP consists in finding the optimal values of $\textbf{x}$, $q$, and \textbf{u} that minimize the objective function
\begin{equation}
 J = \Phi(\mathbf{x}^+(t_0), \ldots, \mathbf{x}^-(t_N); q^+(t_0), \ldots, q^-(t_N); t_0, \ldots, t_N) + \int_{t_0}^{t_f} \Psi(\mathbf{x}, q, \mathbf{u}, t) \, dt,
\label{eq:obj_func}
\end{equation}
written as the sum of Mayer $(\Phi)$ and Lagrange (integral) terms. The bounds of integration $t_0$ and $t_f=t_N$ denote the launch and arrival epochs, respectively. The Mayer term is a function of the discrete event times  and the states immediately before and after them. The integrand $\Psi$ of the Lagrange term depends on the continuous states, controls, and time. 
The system state must satisfy the dynamical constraints expressed by Eq.~\ref{eq:HOCP_model}, path constraints
\begin{equation}
    g_l \leq g(\textbf{x}, q, \textbf{u}, t) \leq g_u,
    \label{eq:path_constr}
\end{equation}
and the boundary conditions
\begin{equation}
    h(\mathbf{x}(t_0), q(t_0), t_0, \mathbf{x}(t_f), q(t_f), t_f) \leq 0. 
    \label{eq:bound_cond}
\end{equation}
Furthermore, the continuous and discrete states and the controls must belong to the respective admissible sets $X$, $Q$, and $U$,
\begin{equation}
   \mathbf{x}(t) \in X, \quad q(t) \in Q, \quad \mathbf{u}(t) \in U, \quad t \in \left[t_0, t_f \right].
    \label{eq:variable_bounds}
\end{equation}
Unlike single-objective problems, where one optimal trajectory is sought, this study focuses on multi-objective optimization to find a set of candidate solutions. The HOCP seeks to determine the sequence of flybys and the LT steering law that optimizes a vector of $n_J$ performance indices ${\bf J}=\left[J_1,J_2, ... ,J_{n_J}\right]$.

\section{Solution approach}
\label{sec:approach}
The high-fidelity form of the HOCP formulated in  Eqs.~\ref{eq:HOCP_model} -- \ref{eq:variable_bounds} is too complex to handle with modest computer resources. Thus, simplifications in the dynamics and constraints are commonly made. In this study, the HOCP is solved through a two-step process. Step 1 conducts a broad search for optimal trajectories, determining both the number and the sequence of flybys. The continuous dynamics is simplified by means of SF transcription \cite{Sims2000}, while the instantaneous GAs are modeled with the two-body approximation. 
A flyby is associated with the crossing of a discontinuity surface $s_j$ (Fig.~\ref{fig:HOCP_geom}). This occurs when the heliocentric position $\mathbf{r}(t_j) $ of the spacecraft coincides with that of a body $b_j$, denoted as $\mathbf{r}_{bj}$, at time $t_j$, i.e.,
\begin{equation}
    s_j = ||\mathbf{r}(t_j) - \mathbf{r}_{bj}(t_j)||  = 0.
\end{equation}
The GA introduces a discontinuity in the spacecraft velocity (Eq.~\ref{eq:HOCP_model}), signaling the beginning of the next trajectory leg. A transfer within a particular interplanetary leg corresponds to $s_j \neq 0$, hence Eqs.~\ref{eq:HOCP_model} - \ref{eq:variable_bounds} represent a single-phase OCP, which is discretised with SF transcription. Step 1 generates a set of Pareto-optimal trajectories evaluated against two performance criteria (i.e., $n_J = 2$): total transfer time ($J_1$) and $\Delta V$ budget  ($J_2$). Subsequently, the user selects the solution that best balances the competing objectives to serve as initial guess for Step 2.

In Step 2, the candidate trajectory from Step 1 is refined through direct optimization, preserving the flyby sequence. The dynamical model given by Eqs. \ref{eq:dynamical_model} - \ref{eq:thrust_direction} is implemented, converting the original HOCP into a single-objective MOCP. Adjacent phases in the MOCP are connected by flyby events, with linkage constraints enforced at each interface to ensure continuity in mass and position. Using a direct collocation approach with the Hermite-Simpson scheme \cite{Topputo2014a}, the MOCP is transcribed into a large-scale parameter optimization problem, which is solved using the IPOPT package \cite{Biegler2006}.

\subsection{Step 1: Multi-objective heuristic search}
\label{sec:multiobjective_search}

The HOCP involves a combination of integer and real variables (representing discrete and continuous dynamics, respectively), along with two conflicting objectives and complex mission constraints. Given these challenges, neither heuristic nor deterministic (i.e., gradient-based) optimization algorithms alone are capable of solving the HOCP effectively \cite{Conway2012, Morante2021}. To address this limitation, this study adopts a popular approach: a nested optimization framework combines both classes of solvers. A heuristic algorithm (NSGA-II \cite{Deb2002}) operates in the outer loop to explore the solution space, while a gradient-based method refines the solutions in the inner loop \cite{Yam2011,Englander2015,Morante2019}. 

Step 1 requires a set of user-defined input parameters (Table~\ref{tab:user_input}). Some of these quantities are bounded, while others have fixed values. The former class includes the launch date $\overline{t}_0$,  launch and arrival $v_\infty$, number of GAs $n_{fb}$, and the flight duration $\overline{T}$ of each leg. The fixed parameters are the launch mass $m_0$ and the dry mass $m_{dry}$, the maximum thrust $F$, the specific impulse $I_{sp}$, the departure and arrival bodies $b_0$ and $b_f$, a list $\{b_1, ..., b_n\}$ of flyby planets with the corresponding minimum flyby altitudes $h_{p_{min}}$, the number $n_{seg}$ of segments in each trajectory leg (typically 10 to 20). Note that the dry mass is not necessarily the final mass, it acts as a constraint that limits propellant consumption. Additionally, the population size $n_{pop}$ (usually in the range 20 to 50) and the number of generations $n_{gen}$ (typically 20 - 100 is sufficient to achieve Pareto front convergence) for the NSGA-II algorithm must be prescribed.

\begin{table}[hbt!]
\centering
\caption{Input parameters}
\begin{tabular}{ll}
\hline
\textbf{Parameter} & \textbf{Definition} \\
\hline \hline
$m_0$ & Launch mass \\ 
$m_{dry}$ & Dry mass \\
$F$ & Maximum thrust  \\ 
$I_{sp}$ & Specific impulse \\  
$[\overline{t}_0^{min}, \overline{t}_0^{max}]$ & Launch date [min, max] \\  
$[v_{\infty 0}^{min}, v_{\infty 0}^{max}]$& Launch hyperbolic excess speed [min, max] \\  
$b_0$  &  Departure body index \\  
$b_f$  & Arrival body index\\  
$\{b_1, ..., b_n\}$ & Set of $n$ candidate flyby body indices\\  
$\{h_{pb1}^{min}, ..., h_{pbn}^{min}\}$& Set of minimum flyby altitudes  \\  
$[n_{fb}^{min}$, $n_{fb}^{max}]$ & Number of GAs [min, max] \\ 
$[\overline{T}_i^{min}$, $\overline{T}_i^{max}]$ & Duration of the $i^{\rm th}$ interplanetary leg [min, max]\\ 
$[v_{\infty f}^{min}$, $v_{\infty f}^{max}]$ &  Hyperbolic excess speed at destination [min, max]\\   
$n_{seg}$ & Number of segments in a trajectory leg \\ 
$n_{pop}$ & Population size (for NSGA-II) \\ 
$n_{gen}$ & Number of generations (for NSGA-II)\\ \hline
\end{tabular}
\label{tab:user_input}
\end{table}

The outer loop assigns values to the design variables that define the trajectory structure—launch date, sequence of flybys, and durations of the individual trajectory legs. These quantities initialize the inner loop, which solves a set of NLPs for each leg using SF transcription. The inner loop returns the state history (position, velocity, and mass) and the thrust‑acceleration profile over each leg. The resulting transfer times and propellant consumptions are then used to compute the fitness metrics  $J_1$ and $J_2$ for the complete trajectory. 

\subsubsection{Outer loop}
\begin{figure}[hbt!]
    \centering
    \includegraphics[width=1.0\linewidth]{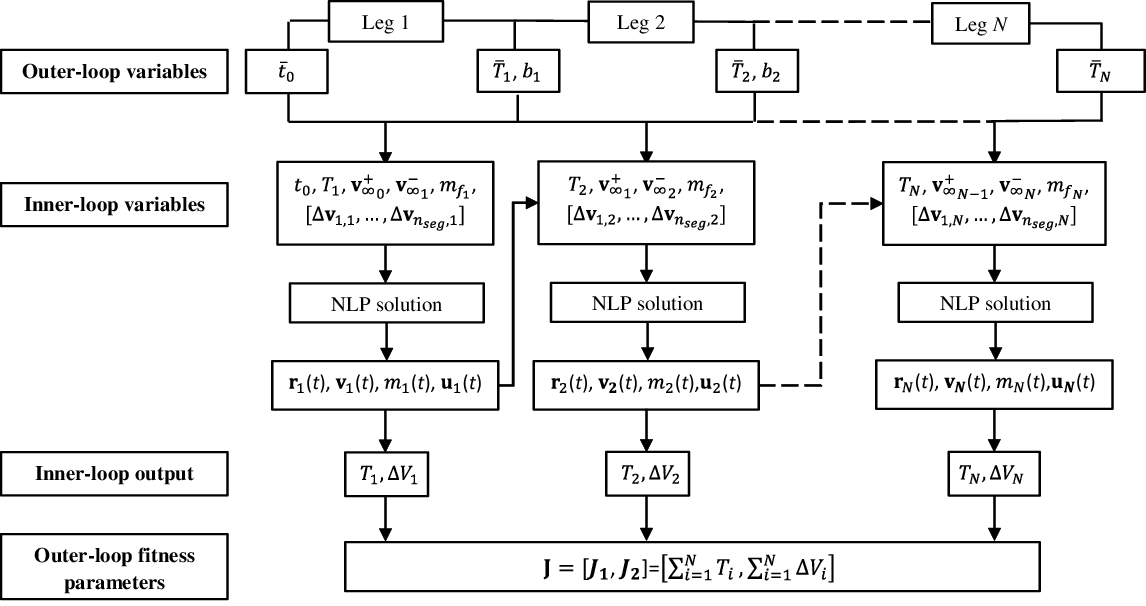}
    \caption{\centering Step 1: nesting between outer and inner loop} 
    \label{fig:flowchart}
\end{figure}
The outer-loop variables are the launch date  $\bar{t}_0$, the number of legs N, the sequence of flyby planets $\{b_1,...,b_{N-1}\}$ and the time of flight of each leg $\bar{T}_i$. NSGA-II assigns values to these quantities taking into account the user-specified constraints (Table~\ref{tab:user_input}).  For example, $n_{fb}^{min} \le N-1 \le n_{fb}^{max}$. Note that a given flyby sequence may not include all the candidate bodies, and each body can be visited multiple times. The information is passed to the inner loop, which computes the total impulse $\Delta V_i$ and refined transfer time $T_i$ of each leg, obtaining the fitness parameters $J_1$ and $J_2$,
\begin{equation}
     {\bf J} = \left[ J_1, J_2\right] = \left[ \sum_{i=1}^N T_i, \sum_{i=1}^N \Delta V_i\right].
     \label{eq:total_cost}
\end{equation}

Figure~\ref{fig:flowchart} illustrates the structure of outer-loop/inner-loop nesting. Details about the heuristic search, i.e., genetic operations such as selection, crossover, and mutation, are not shown explicitly. 

The individuals in the population are end-to-end trajectories computed by the inner loop. These are evaluated by NSGA-II on the basis of $J_1$ and $J_2$. Using the Pareto dominance relation and crowding distance, the algorithm then selects the fittest individuals to form the next generation. The crossover combines the genetic material (i.e., guessed values of outer-loop optimization variables) from two parent trajectories to produce the offspring, while the mutation introduces random perturbations to the outer-loop variables (e.g., shifting the launch date or altering a flyby body index) to maintain population diversity and avoid premature convergence \cite{Deb2002}. This process (i.e., evaluation, selection, crossover, and mutation) continues over $n_{gen}$ generations.  This user-defined limit must be sufficiently large to obtain a good approximation of the optimal trade-off surface while maintaining tractable computational effort. 

Through successive generations, the genetic algorithm minimizes the quantities in Eq.~\ref{eq:total_cost} to identify the optimal combination of trajectory legs. If an infeasible leg is encountered (e.g., due to thrust limitations, or if the duration exceeds the upper bound), a large penalty cost is returned to the outer loop and the trajectory is discarded. 

The dimension of the outer-loop optimization problem varies dynamically with the number of flybys in each candidate trajectory. This variability is accommodated through the implementation of a null-gene technique \cite{Gad2011}, wherein null values within the decision vector are systematically disregarded during genetic operations. Only active (non-null) parameters are incorporated into the trajectory construction. 
 
\begin{table}[hbt!]
\centering
\caption{\centering Inner-loop variables and their bounds. $\Delta\overline{t}_0 = \overline{t}_0^{max} -\overline{t}_0^{min}$, $m_{0i}$ is the mass at the start of leg $i$, and $v_{bi}$ is the heliocentric speed of body $b_i$}
\begin{tabular}{lll}  
\hline
\textbf{Variable} &  \textbf{Definition} & \textbf{Range} \\ \hline \hline
$t_0$ & Launch date & $\overline{t}_0 - 0.1\Delta\overline{t}_0 \le t_0 \le$ \\
& & $\overline{t}_0 + 0.1 \Delta\overline{t}_0$ \\
$T_i$ & Transfer time in leg $i$ & $0.9\;\overline{T}_i \le T_i \le 1.1\;\overline{T}_i$ \\
${\mathbf{v}_\infty^+}_0$ &  Launch hyperbolic excess velocity & $||{\mathbf{v}_\infty^+}_0|| \le v_{\infty_0}^{max}$ \\
${\mathbf{v}_\infty^+}_{i-1}$  & Departure vel. from first planet of leg $i$&  $ ||{\mathbf{v}_\infty^+}_{i-1}|| \le v_{bi-1}$\\
${\mathbf{v}_\infty^-}_i$ & Arrival vel. to second planet of leg $i$& $||{\mathbf{v}_\infty^-}_i|| \le v_{bi}$\\
$m_{f_i}$ & Final mass in leg $i$ & $m_{dry} \le m_{f_i} \le m_{0i}$\\
$\Delta \mathbf{v}_{j,i} $& $j^{\rm th}$ normalized impulse in leg $i$  & $||\Delta \mathbf{v}_{j,i}|| \le 1$\\ \hline
\end{tabular}
\label{tab:inner-loop_vars}
\end{table}
 
\subsubsection{Inner loop}
\label{sec:inner_loop}
The inner loop solves an NLP for each trajectory leg. The optimization variables of leg $i$ are the departure and arrival hyperbolic excess velocities (${\bf v}_{\infty\; i-1}^+$, ${\bf v}_{\infty\; i}^-$), the terminal mass $m_{fi}$, and the impulses resulting from the application of SF transcription. To improve the conditioning of the problem, instead of the physical impulses $\Delta \mathbf{V}_{j,i}$ ($j^{\rm{th}}$ impulse of the $i^{\rm{th}}$ leg), the solver operates with normalized quantities $\Delta \mathbf{v}_{j,i}$ such that

\begin{equation}
\Delta \mathbf{V}_{j,i} = \Delta V_{j,i}^{max} \Delta \mathbf{v}_{j,i}  \quad \quad  \; j = 1,...,n_{seg}, \quad \; i = 1,...,N,
\end{equation}
where $\Delta V_{j,i}^{max}$ is the maximum impulse that can be attained by continuous thrusting over the segment:
\begin{equation}
\Delta V_{j,i}^{max} = \frac{Fdt_i}{m_{j,i}}.
\end{equation}
$dt_i = T_i/n_{seg}$ is the duration of the segments on the $i^{\rm{th}}$ leg and $m_{j,i}$ is the spacecraft mass. Therefore,
\begin{equation}
||\Delta \mathbf{v}_{j,i}||\ \leq 1 \quad \quad \forall \; j ,i.
\label{eq:DV_cons}
\end{equation}

The objective is to maximize the final mass (which is equivalent to minimizing the total $\Delta V$). The SF model replaces the continuous thrust with impulsive maneuvers, thereby avoiding the numerical integration of the equations of motion and reducing the computational load.  In addition, unlike shape-based methods, the SF model is flexible and robust in handling complex mission constraints \cite{Englander2012}. 

\begin{figure}[hbt!]
    \centering
    \includegraphics[width=0.7\linewidth]{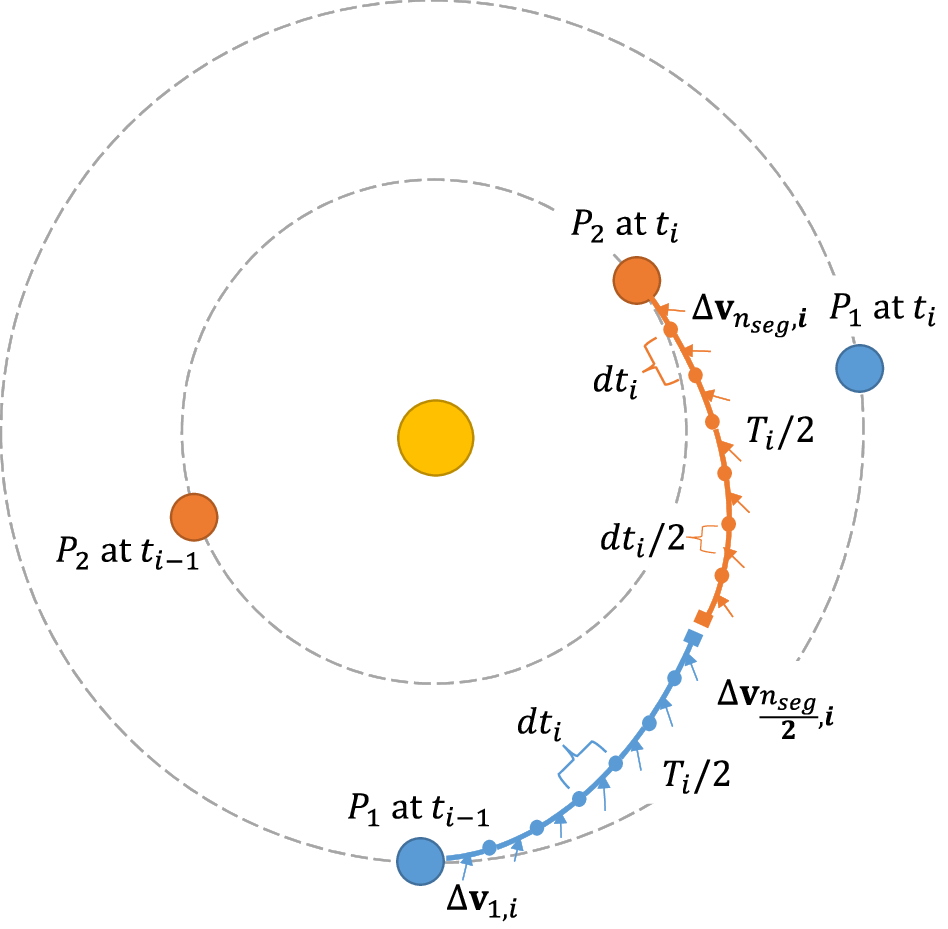}
    \caption{\centering Illustration of a representative interplanetary leg modeled with SF transcription}
    \label{fig:SF_geom}
\end{figure}

Figure~\ref{fig:SF_geom} shows a generic leg, connecting planets $P_1$ and $P_2$. The trajectory, discretized into an even number of segments,  is divided into two branches of equal duration. An impulse is applied at the midpoint of each segment. The trajectory is propagated forward in time from $P_1$ for half of the transfer time $T_i$ and backward in time from $P_2$ for the same duration. The changes in position and velocity between impulses are computed assuming a two-body dynamical model with the Sun as the primary. Kepler's equation is solved with a third-order method \cite{Conway1986} .  The variations of mass are obtained inserting the discrete impulses into Tsiolkovsky’s rocket equation. For details, the reader is referred to \cite{Sims2000} and \cite{Englander2017}.

The initial conditions for the forward and backward propagation arcs are the spacecraft states (position, velocity, and mass) at the departure and arrival planets of each leg. The positions coincide with the planets, while the departure mass $m_{0i}$ equals the launch mass (first leg) or the final mass in the preceding leg. The velocities at $P_1$ and $P_2$, the arrival mass $m_{fi}$, and the impulses $\Delta \mathbf{v}_{j,i}$ are unknown. These quantities are treated as optimization parameters. 

To improve the convergence of the NLP solver, planetocentric instead of heliocentric velocities are used as decision variables at $P_1$ and $P_2$ . This reduces the problem size by eliminating the arrival event constraint in the case of a rendezvous, because the relative velocity with respect to $P_2$ is zero. Therefore, the variable ${(\mathbf{v}_\infty^-)}_N$ in Fig.~\ref{fig:flowchart} is excluded when a rendezvous event occurs in the last leg. The inner-loop optimization variables and their bounds are listed in Table~\ref{tab:inner-loop_vars}.

Dynamical continuity is enforced at the midpoint of the leg (the terminal points of the blue and orange arcs in Fig.~\ref{fig:SF_geom}). The mismatches in position, velocity, and mass $(\Delta \mathbf{r},\Delta \mathbf{v}, \Delta m
)$ must satisfy
\begin{equation}
||\Delta \mathbf{r}|| \le \varepsilon_r, \quad||\Delta \mathbf{v}|| \le \varepsilon_v, \quad ||\Delta m|| \le \varepsilon_m,
\end{equation}
where $\varepsilon_r$, $\varepsilon_v$, and $\varepsilon_m$ are suitable tolerances. In this study, $\varepsilon_r = 10^{-6}$au, $\varepsilon_v = 10^{-3}v_E$, and $\varepsilon_m = 10^{-3}m_0$, with au and $v_E$ denoting the astronomical unit and Earth's heliocentric speed, respectively.

There are also event-related constraints that must be enforced to ensure the satisfaction of the mission requirements. For the first leg, the launch hyperbolic excess speed must remain within the specified limits, i.e.,
\begin{equation}
    v_{\infty 0}^{min} \leq ||\mathbf{v}_{\infty 0}^+||  \le v_{\infty 0}^{max}.
\end{equation}
The arrival hyperbolic excess speed in the last leg may be restricted to a specific range too. In such case, the constraint in Eq.~\ref{eq:arr_vinf} must be included:
\begin{equation}
    v_{\infty f}^{min} \leq ||\mathbf{v}^-_{\infty N}||  \le v_{\infty f}^{max}.
    \label{eq:arr_vinf}
\end{equation}
A flyby event occurs at the beginning of all legs except for the first one. Two additional constraints are required: (1) the hyperbolic excess speed before and after the flyby must be equal,
\begin{equation}
    ||\mathbf{v}^-_{\infty i}|| = ||\mathbf{v}^+_{\infty i}||, \quad  i = 1,..., N-1,
    \label{eq:flyby_cons1}
\end{equation}
and (2) the flyby pericenter altitude must be above the minimum value $h_{pbi}^{min}$ set by the user,
\begin{equation}
    \frac{\mu_{bi}}{||\mathbf{v}^-_{\infty i}||^2}\left( \frac{1}{\sin(\delta/2)} - 1\right) \ge (R_{bi} + h_{pbi}^{min}),
    \label{eq:flyby_cons2}
\end{equation}
where $\mu_{bi}$ and $R_{bi}$ are the standard gravitational parameter and mean radius of the $i^{\rm{th}}$ flyby body, respectively. The flyby deflection angle $\delta_i$ is obtained from
\begin{equation}
     \delta_i = \arccos\left( \frac{\mathbf{v}^-_{\infty i} \cdot \mathbf{v}^+_{\infty i}}{||\mathbf{v}^-_{\infty i}||^2}\right).
    \label{eq:flyby_cons4} 
\end{equation}

The main challenge in solving the inner-loop optimization problem is providing a good initial guess to the NLP solver. A popular approach in the literature is the use of stochastic methods, such as MBH \cite{Yam2011,Englander2015}. However, MBH is computationally expensive, because it searches for a global optimum from randomly generated guesses. Since optimization is carried out separately for each leg, a low-quality guess is sufficient in most cases, due to the robustness of the SF model \cite{Englander2015}.

Following \cite{Morante2019}, in this work the starting values of the launch date and the transfer time are supplied by the outer loop. The thrust direction is aligned with the local circumferential direction, whereas its magnitude is initialized to 50\% of the maximum value. The approximate final mass and hyperbolic excess velocity at the arrival planet of the leg are computed from the initial guess of the control inputs.

The initial guess for the hyperbolic excess velocity at the first planet of the leg depends on the event type: launch or flyby. For a launch event, the magnitude is set to the user-specified upper bound $v_{\infty_0}^{max}$. The direction is chosen aligned to the heliocentric velocity of the departure planet, assuming it follows a circular orbit; antiparallel to the planet's velocity if the next celestial body in the trajectory is closer to the Sun, and parallel otherwise.
For a flyby event, the initial estimate of the post-flyby hyperbolic excess speed is obtained from Eq.~\ref{flyby_model}, using the deflection angle corresponding to the minimum flyby altitude and setting the angle $\zeta$ equal to the orbital inclination of the arrival planet.

\subsection{Step 2: Higher-fidelity optimization}

In Step 2, the user selects promising trajectories computed in Step 1 as the initial guess of a refined optimization process based on Eqs.~\ref{eq:dynamical_model} - \ref{eq:thrust_direction}. The differential equations governing the motion (Eq.~\ref{eq:dynamical_model}) are transcribed into a set of algebraic equality constraints with the Hermite-Simpson collocation scheme. This is done by splitting the trajectory into a number of small segments and constructing a third-order interpolating polynomial to estimate the derivatives of the state variables at the midpoints (the collocation points) \cite{Topputo2014a}. 

The flyby sequence is kept fixed, hence the original HOCP (Eqs.~\ref{eq:HOCP_model} - \ref{eq:variable_bounds}) reduces to a MOCP. Each flyby body acts as an interface between adjacent phases in the MOCP, with linkage constraints to enforce continuity in position and mass at the boundary, while the velocity immediately after the GA is computed using Eq.~\ref{flyby_model}.

At this stage, the goal is to maximize the final mass while maintaining the total transfer time computed in Step 1. This is a single-objective optimization, with only the Mayer term included in the performance index
\begin{equation}
    J = -m(t_f).
\end{equation}
 
\section{Applications}
\label{sec:applications}

This section demonstrates the performance of the new algorithm for designing and optimizing LT, gravity‑assisted interplanetary trajectories. Two case studies are presented: a rendezvous mission to the Ulysses spacecraft and a multi‑flyby transfer to Saturn. The first highlights the robustness of the method when targeting highly-inclined orbits, while the second showcases its ability to identify optimal trajectories that exploit multiple GAs and achieve a low arrival hyperbolic excess speed. All numerical simulations were carried out in MATLAB R2024a on a 64‑bit Windows 10 system equipped with an Intel Xeon Gold 6136 processor (3.00 GHz). This is a modest CPU by current standards.

\subsection{Rendezvous LT trajectory to the Ulysses spacecraft}
The Ulysses spacecraft follows a heliocentric orbit inclined 80$^{\circ}$ relative to the ecliptic. Launched jointly by NASA and ESA on 6 October 1990, its mission was to observe the Sun at all latitudes, including the polar regions. Its transfer trajectory used a single Jupiter GA \cite{Smith1991}. The maneuver required a large heliocentric velocity to achieve the plane change. The launch hyperbolic excess speed was 11.3~km/s ($C3=128\,\text{km}^2/\text{s}^2$), the highest ever achieved at the time. To illustrate the capability to target highly-inclined orbits, we present a trajectory designed to rendezvous with the Ulysses probe. The spacecraft in pursuit is launched during the year 2002, when Jupiter has completed one orbital period after the launch of Ulysses. This way, the phase of the planet is suitable for the plane change maneuver, which must occur when Jupiter is close to the descending node of Ulysses' orbit. Note that Ulysses' trajectory was effectively ballistic, with only minor mid-course corrections. Therefore, reproducing the original mission would not illustrate the low-thrust capability of the algorithm. A rendezvous with a later launch date has been chosen instead. Because Ulysses has a shorter orbital period than Jupiter, its phasing is not optimal at the time of the GA, forcing the use of the propulsion system. Moreover, to further differentiate the mission profiles, the launch energy has been limited to $121\,\text{km}^2/\text{s}^2$, slightly below Ulysses.

The assumed propulsion system performance corresponds to the BHT-200 Hall‑effect thruster \cite{Conversano2013}, operating at 200~W of electrical power. This is compatible with the design of the Ulysses spacecraft, which was powered by a 280~W radioisotope thermoelectric generator \cite{Wenzel1989}. The user input is listed in Table~\ref{tab:mission_par_Ulysses}.

\begin{table}[hbt!]
    \centering
    \begin{tabular}{ll}
    \hline
        \textbf{Parameter} &  \textbf{Value}\\
        \hline \hline
        $m_0$	& 371 kg \\
        $F$ & 12.8 mN \\
        $I_{sp}$ &	1390 s\\
        $[\overline{t}_0^{min},\overline{t}_0^{max}]$   & [1 Jan 2002, 31 Dec 2002] \\
        $[v_{\infty 0}^{min},v_{\infty 0}^{max}]$&  [8, 11] km/s  \\
        Departure body	& Earth \\
        Arrival body	& Ulysses spacecraft \\
        Flyby body	& Jupiter \\
        $h_{pb1}^{min}$ & $400 \times 10^3$ km\\
        $[n_{fb}^{min}, n_{fb}^{max}]$ & [1, 1] \\
        $[\overline{T}_1^{min},\overline{T}_1^{max}],  [\overline{T}_2^{min}, \overline{T}_2^{max}] $ & [200, 1000], [200, 2000] day \\
        $[v_{\infty f}^{min},v_{\infty f}^{max}]$& [0, 0] km/s\\
        $n_{seg}$ & 20 \\
        $n_{pop}$ & 20 \\
        $n_{gen}$ & 10 \\
        \hline
    \end{tabular}
    \caption{User input for the rendezvous mission to the Ulysses spacecraft}
    \label{tab:mission_par_Ulysses}
\end{table}

\begin{figure}[hbt!]
    \centering
    \includegraphics[width=0.8\linewidth]{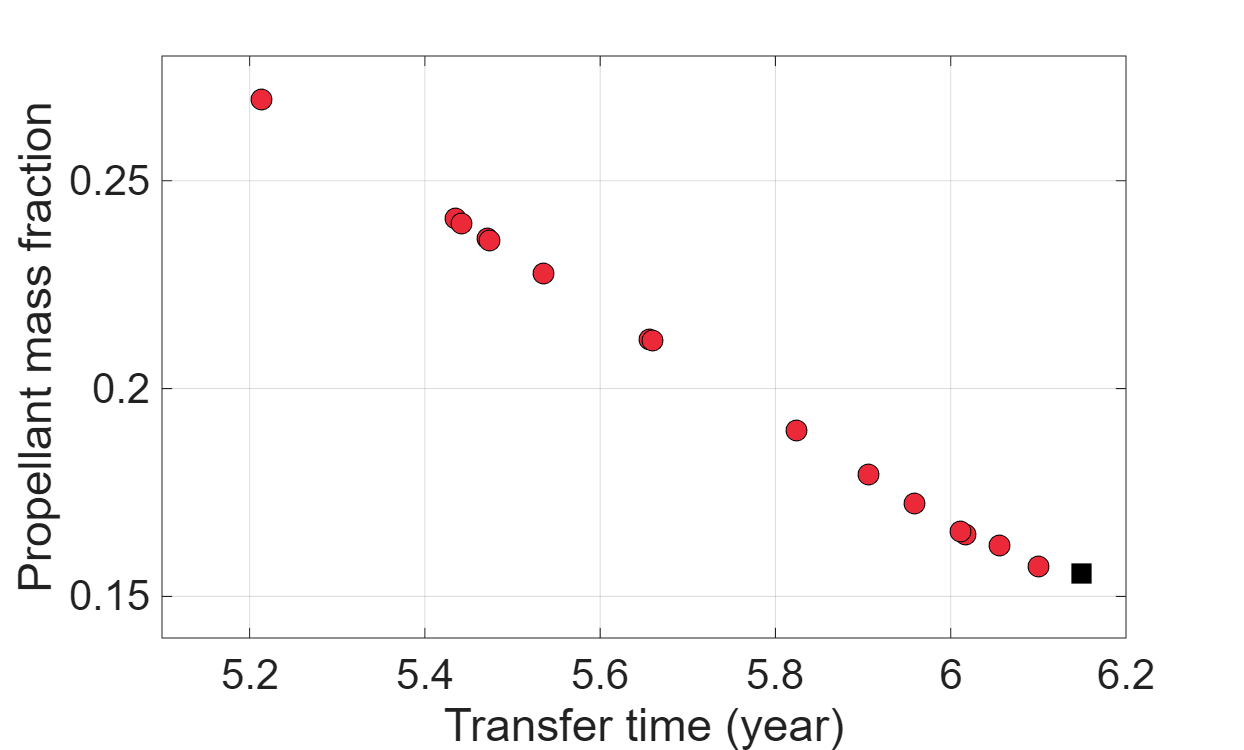}
    \caption{Rendezvous with the Ulysses spacecraft: Pareto Front of the Step 1 solutions. The black square represents the trajectory selected for refinement}
    \label{fig:Pareto_Ulysses}
\end{figure}

Step 1 yields the Pareto Front shown in Fig.~\ref{fig:Pareto_Ulysses} in 4 minutes. The transfer time ranges between 5.21 and 6.14 years, with propellant mass fractions between 27\% and 16\%.

\begin{figure}[hbt!]
    \centering
    \includegraphics[width=0.8\linewidth]{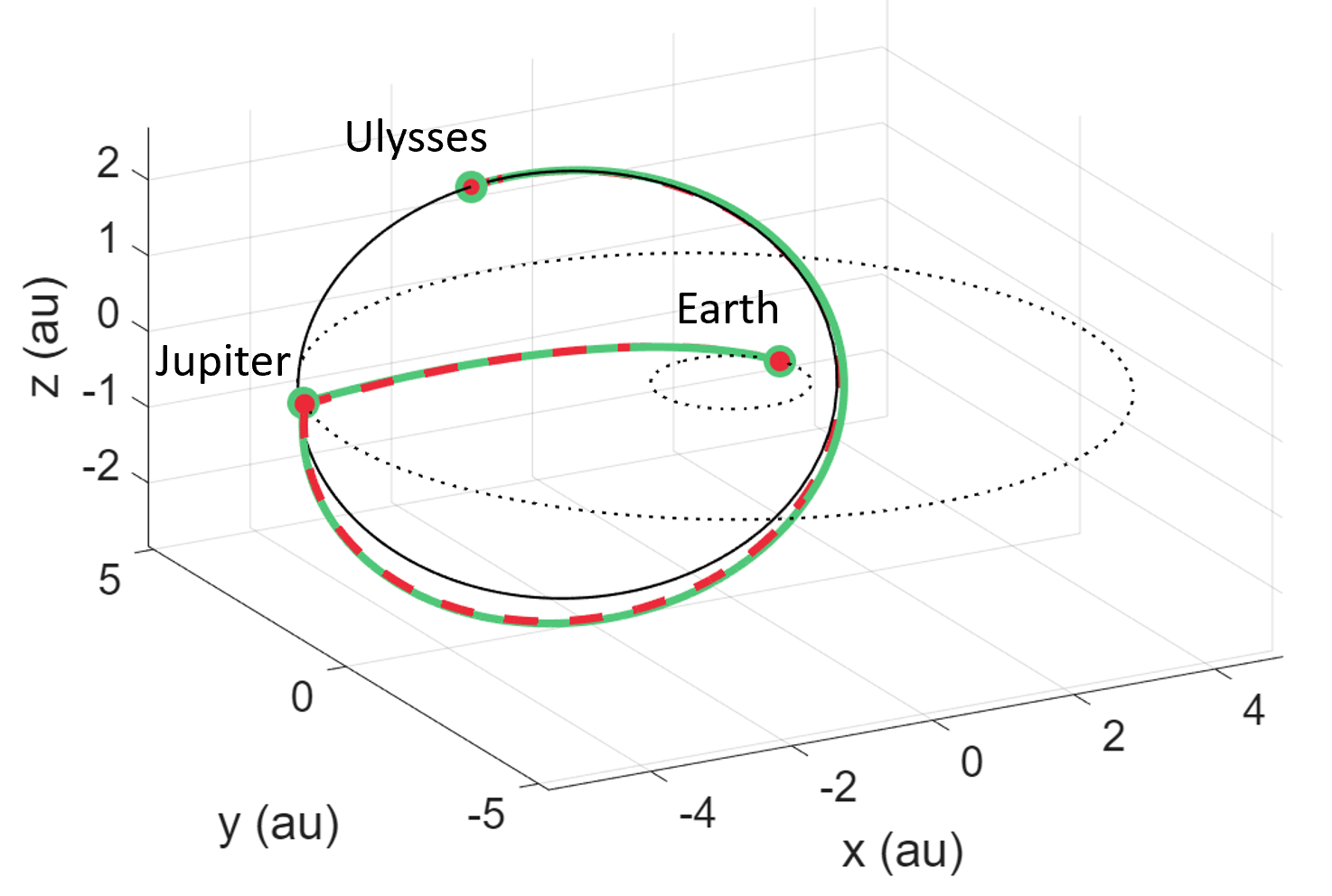}
    \caption{\centering Comparison of the selected Step 1 Earth-Jupiter-Ulysses trajectory (dashed red) with the corresponding Step 2 solution (solid green). The solid black line is the orbit of Ulysses}
    \label{fig:Step1_2_Ulysses}
\end{figure}

\begin{figure}[hbt!]
    \centering
    \includegraphics[width=0.7\linewidth]{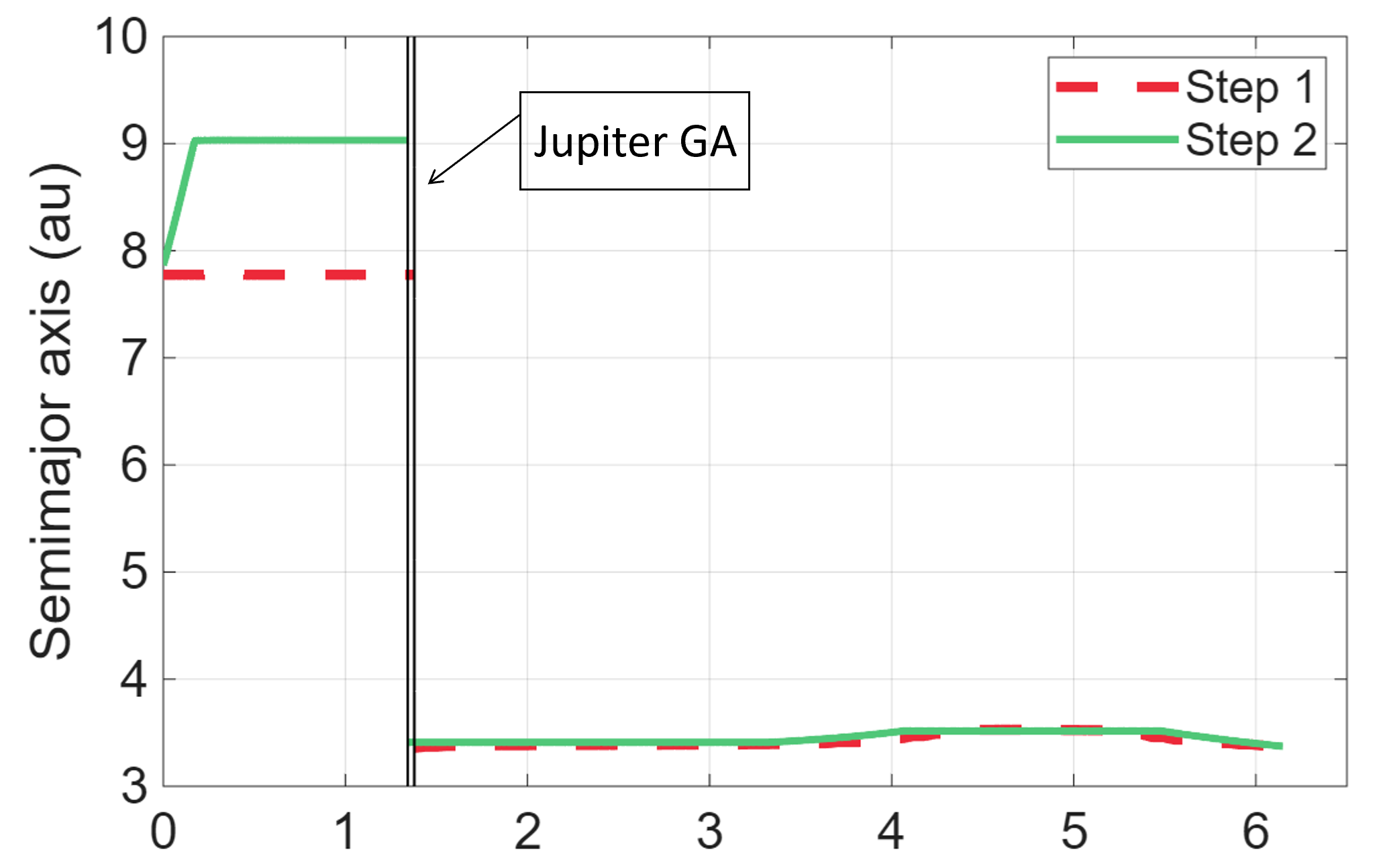}
    \includegraphics[width=0.72\linewidth]{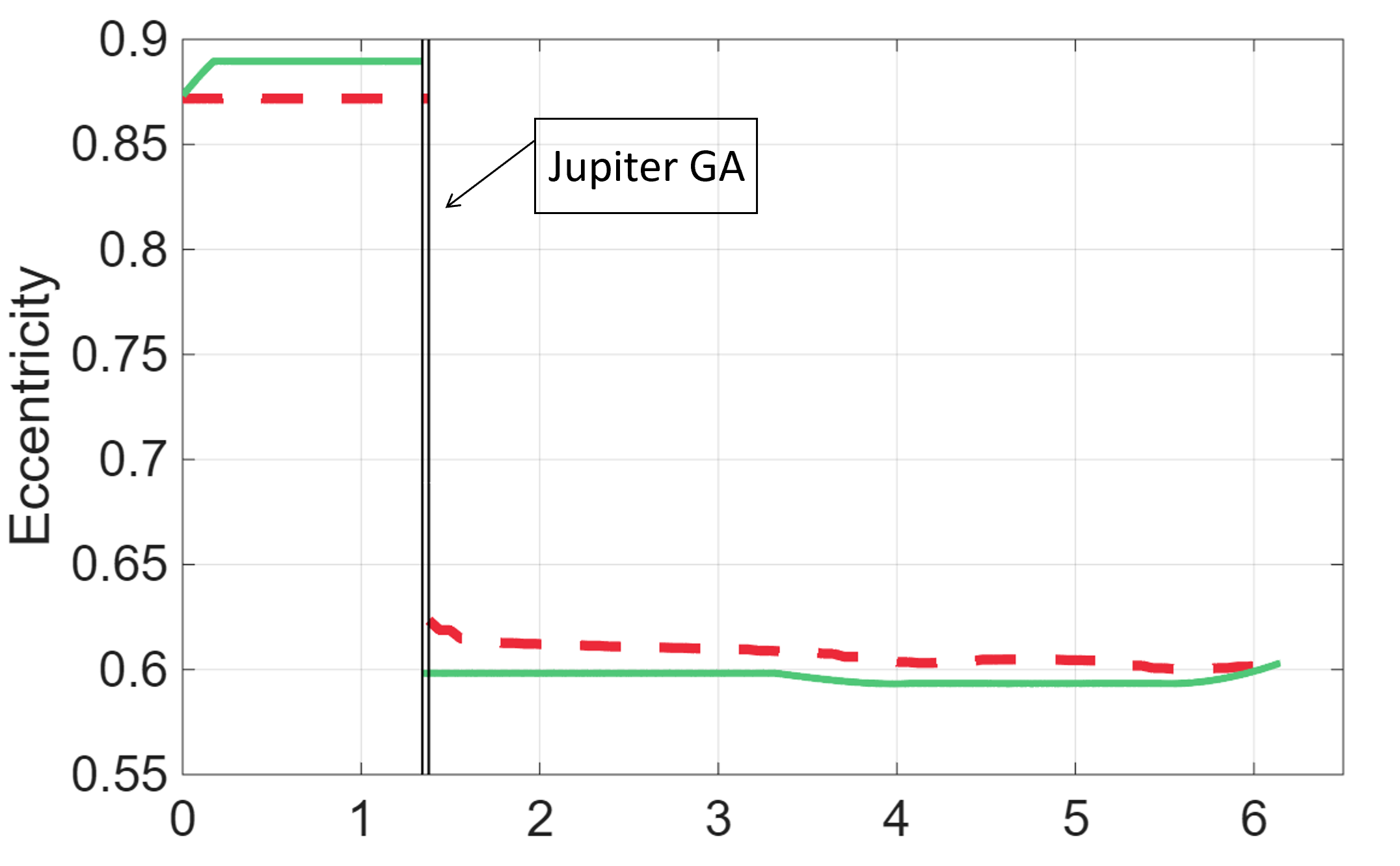}
    \includegraphics[width=0.69\linewidth]{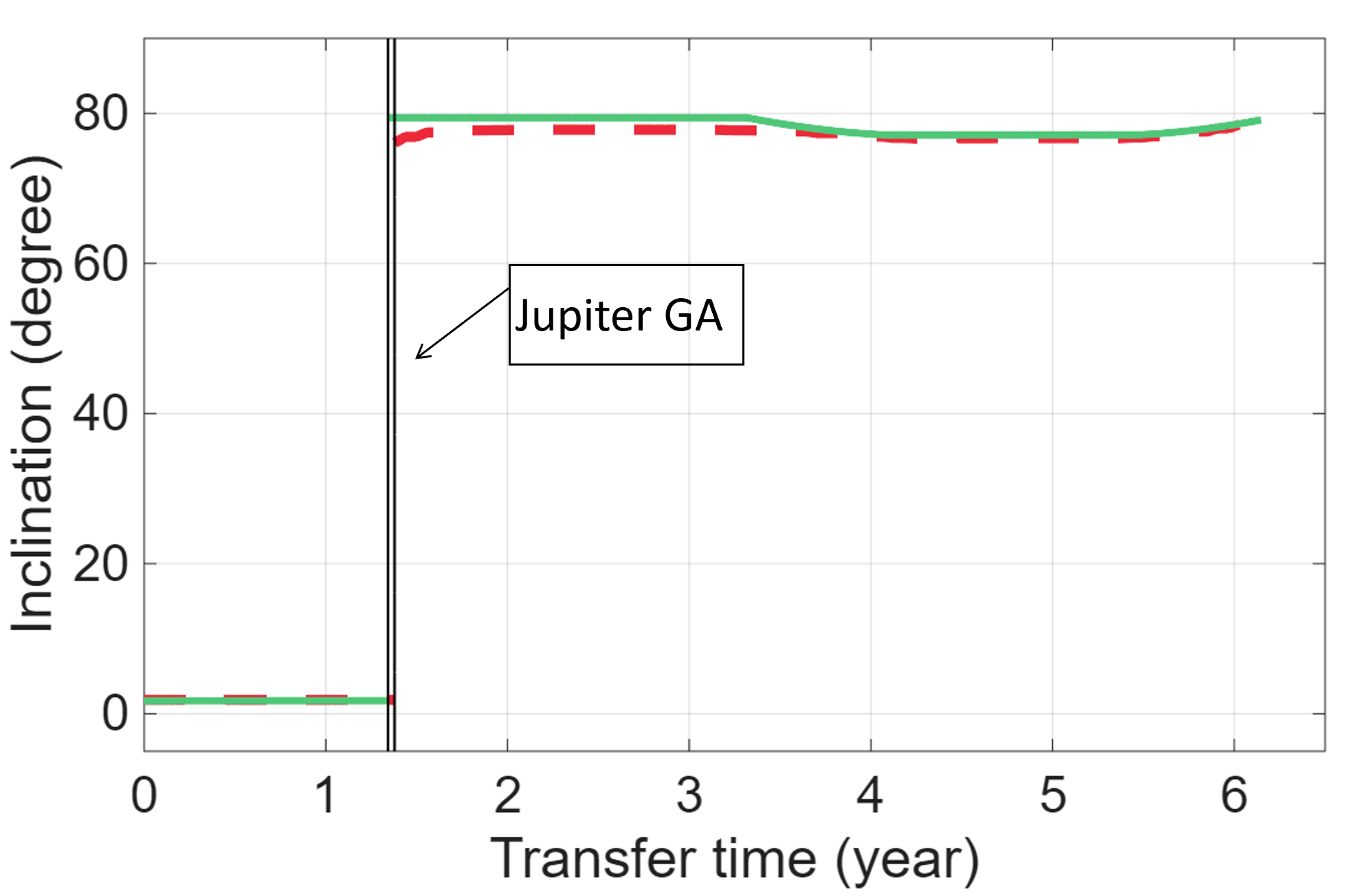}
    \caption{\centering Evolution of semimajor axis (top), eccentricity (middle), and inclination (bottom) of the selected Step 1 Earth-Jupiter-Ulysses trajectory and the corresponding Step 2 solution}
    \label{fig:Step1_2_sma}
\end{figure}

\begin{figure}[hbt!]
    \centering
    \hspace{0.1cm} \includegraphics[width=0.75\linewidth]{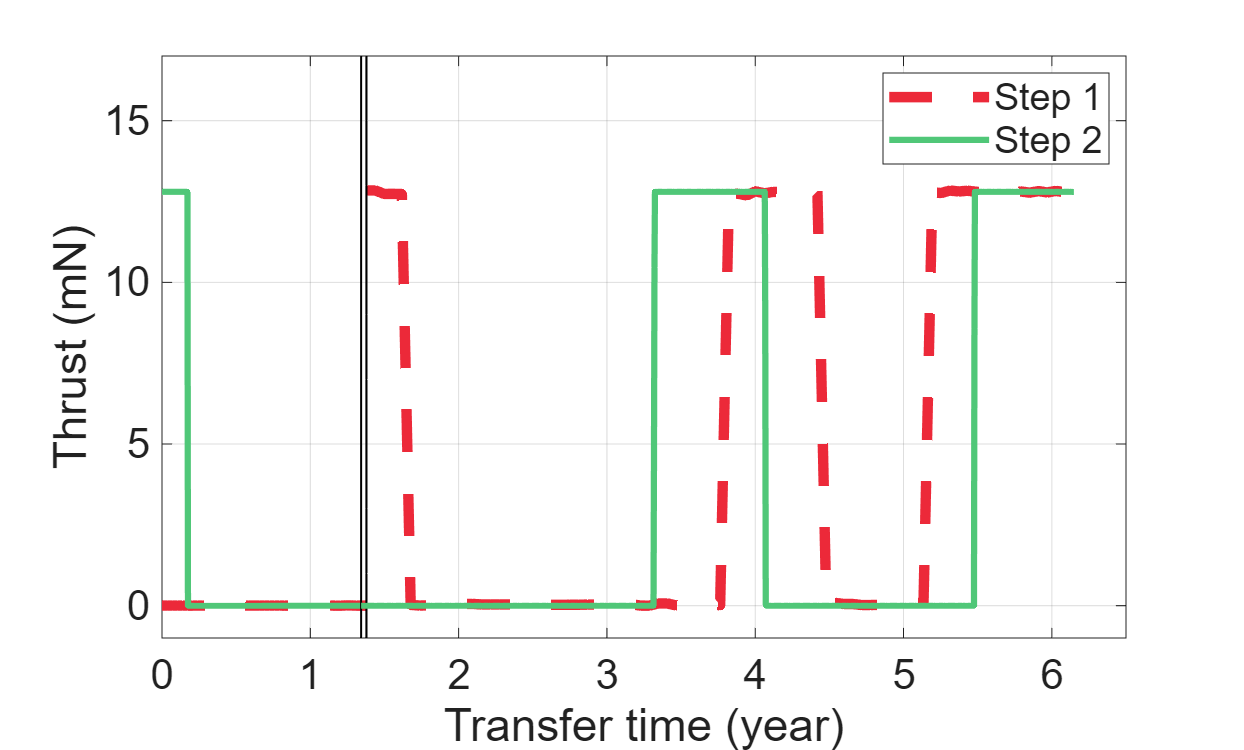}
    \includegraphics[width=0.77\linewidth]{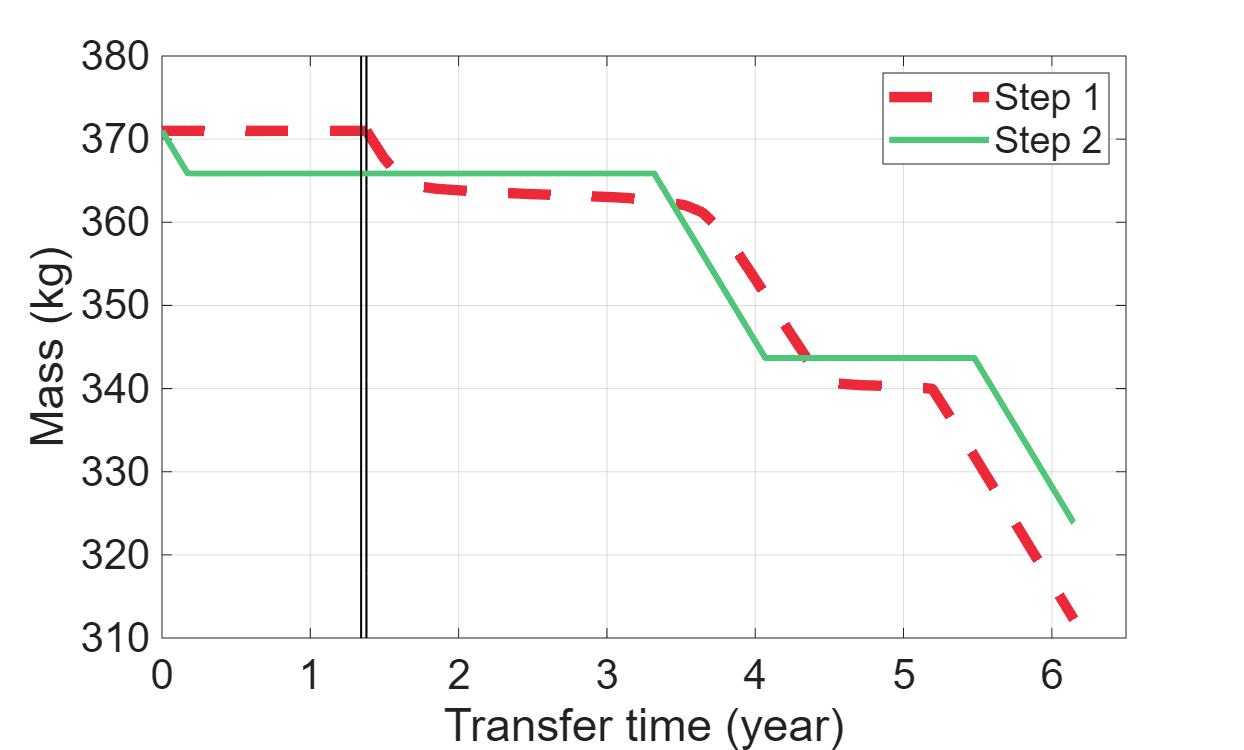}
    \caption{\centering Thrust levels (top) and mass evolution (bottom) for the selected Step 1 Earth-Jupiter-Ulysses trajectory and the corresponding Step 2 solution}
    \label{fig:Ulysses_Mass_Thrust}
\end{figure}

For Step 2, the trajectory with the longest time of flight (6.14 years) was selected for refinement. The Earth-Jupiter and Jupiter-Ulysses legs were discretized with 200 and 300 segments, respectively. Setting a tolerance of $10^{-6}$ for the IPOPT solver, the solution was obtained after 149 iterations (17 minutes). Figures~\ref{fig:Step1_2_Ulysses} - \ref{fig:Ulysses_Mass_Thrust} and Table~\ref{tab:Sol12_comp} provide a comparison with the Step 1 solution. 

\begin{table}[hbt!]
    \centering
    \begin{tabular}{lll}
    \hline
\textbf{Parameter}        & \textbf{Step 1} &  \textbf{Step 2}\\
        \hline \hline
        Launch hyperbolic excess speed (km/s)	& 11.0 &	11.0 \\
        Launch date & 16 Oct 2002   & 14 Oct 2002 \\
        Flyby altitude (10$^3$ km)& 443	&   507 \\
        Flyby hyperbolic excess speed (km/s) & 13.2	& 13.7 \\
        Flyby $\zeta$ angle (degree)& 39.3	& 39.2 \\
        Earth-Jupiter transfer time (year) &	1.34 &	1.34 \\
        Jupiter-Ulysses transfer time (year) &	4.80 &	4.80 \\
        Total transfer time (year)	& 6.14	& 6.14 \\
        Final mass (kg)	& 312	& 324 \\
        \hline
    \end{tabular}
    \caption{\centering Rendezvous with Ulysses: comparison between the selected Step 1 trajectory and the corresponding Step 2 solution}
    \label{tab:Sol12_comp}
\end{table}
The Step 2 trajectory achieves a 3.2\% lower propellant consumption, even though the Earth–Jupiter leg is ballistic in the Step 1 approximation. This difference arises because Step 1 optimizes each leg independently within the inner loop. It favors arrival at Jupiter with the maximum possible mass, producing a suboptimal global solution. In contrast, the Step 2 optimizer selects conditions that improve the effectiveness of the Jupiter GA, improving the overall fitness of the solution. To this effect, it performs a short burn just after launch (Fig.~\ref{fig:Ulysses_Mass_Thrust}), when the heliocentric velocity is largest, maximizing the mechanical power delivered by the propulsion system. In contrast, the Step 1 solution uses an impulse right after the flyby to compensate for the less effective GA. Afterwards, both solutions require a mid-course correction to insert the spacecraft into an intercept trajectory, followed by a terminal impulse to match the velocity of Ulysses. This example demonstrates that the Step 1, despite its simplified dynamical model, is able to identify near-optimal trajectories that serve as excellent initial guesses for subsequent higher‑fidelity optimization.

It is worth noting that shape‑based optimization tools, such as MOLTO‑IT \cite{Morante2019} and its 3D extension \cite{Burhani2023}, were unable to identify feasible solutions for the Ulysses mission. This limitation stems from the surrogate dynamical models employed: planar and 3D generalized logarithmic spirals \cite{Roa2016a,Roa2016b}. These approximations are not suitable for problems requiring large changes of orbital inclination. As a result, they fail to capture the dynamics needed to design such a challenging trajectory.

\subsection{Multi-flyby mission to Saturn}

This section demonstrates the capability of the new algorithm to search for feasible LT trajectories involving multiple flybys. Fantino et al. \cite{Fantino2023} designed a mission to Saturn leveraging three GAs with Venus and Earth. The trajectory minimized the launch $C3$ while reducing the arrival hyperbolic excess speed to 1 km/s and considering power availability limitations. The reduced $v_\infty$ enabled unpowered Saturn orbit insertion via a GA maneuver with Titan.  We adopt similar mission parameters for the interplanetary trajectory design, as summarized in Table~\ref{tab:mission_par_Saturn}. In particular, the departure hyperbolic excess speed is fixed to the value reported in \cite{Fantino2023}. The maximum thrust and specific impulse correspond to the performance of the PPS-X00 thruster at a 650 W power level \cite{Vaudolon2018,Fantino2023}. 

\begin{table}[hbt!]
    \centering
    \begin{tabular}{ll}
    \hline
        \textbf{Parameter} &  \textbf{Value}\\
        \hline \hline
        $m_0$	& 1500 kg \\
        $F$ & 36 mN \\
         $I_{sp}$ &	1600 s\\
        $[\overline{t}_0^{min},\overline{t}_0^{max}]$& [1 Jan 2028, 31 Dec 2028] \\
        $[v_{\infty 0}^{min},v_{\infty 0}^{max}]$&  [5.2, 5.2] km/s  \\
        Departure body	& Earth \\
        Arrival body & Saturn \\
        Flyby bodies	& Venus, Earth \\
        $\{h_{pb1}^{min},h_{pb2}^{min}\}$& \{200, 200\} km \\
        $[n_{fb}^{min}, n_{fb}^{max}]$ & [2, 3] \\
         $[\overline{T}_1^{min}, \overline{T}_1^{max}], [\overline{T}_2^{min}, \overline{T}_2^{max}]$ &  [0.1, 3.0] , [0.1, 3.0] year\\
         $[\overline{T}_3^{min}, \overline{T}_3^{max}], [\overline{T}_4^{min}, \overline{T}_4^{max}]$ & [0.1, 3.0] , [2.0, 10.0] year\\
        $[v_{\infty f}^{min},v_{\infty f}^{max}]$& [1.0, 1.0] km/s\\
        $n_{seg}$ & 20 \\
        $n_{pop}$ & 20 \\
        $n_{gen}$ & 50 \\
        \hline
    \end{tabular}
    \caption{User input for the Saturn mission}
    \label{tab:mission_par_Saturn}
\end{table}

\begin{figure}[hbt!]
    \centering
    \includegraphics[width=0.9\linewidth]{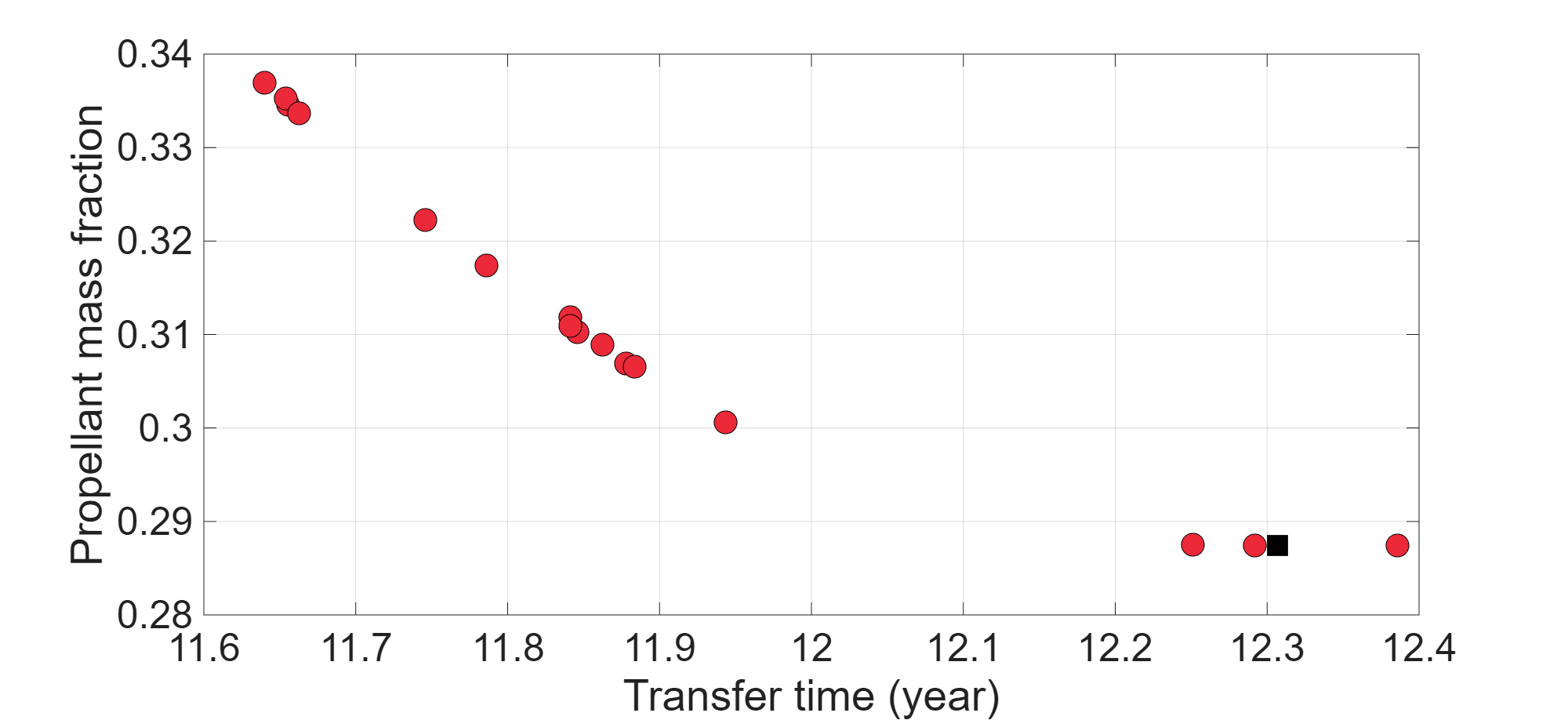}
    \caption{Pareto Front of the multi-flyby mission to Saturn (Step 1). The black square represents the trajectory selected for refinement}
    \label{fig:Pareto_Saturn}
\end{figure}

The heuristic search ran for 50 generations, with a population of 20 individuals and a mesh of 20 segments per leg. The computation took 56 minutes, producing the Pareto front shown in Fig.~\ref{fig:Pareto_Saturn}. All resulting trajectories belong to the Earth–Venus–Venus–Earth–Saturn (EVVES) family, consistent with the findings of \cite{Fantino2023}. Although other families (e.g., EVEES) emerged in separate Step 1 runs, their performance was consistently inferior to that of the EVVES solutions. This behavior is expected, as the heuristic algorithm initializes the search with randomly selected flyby sequences.

\begin{figure}[hbt!]
    \centering
    \hspace{0.3cm}\includegraphics[width=0.835\linewidth]{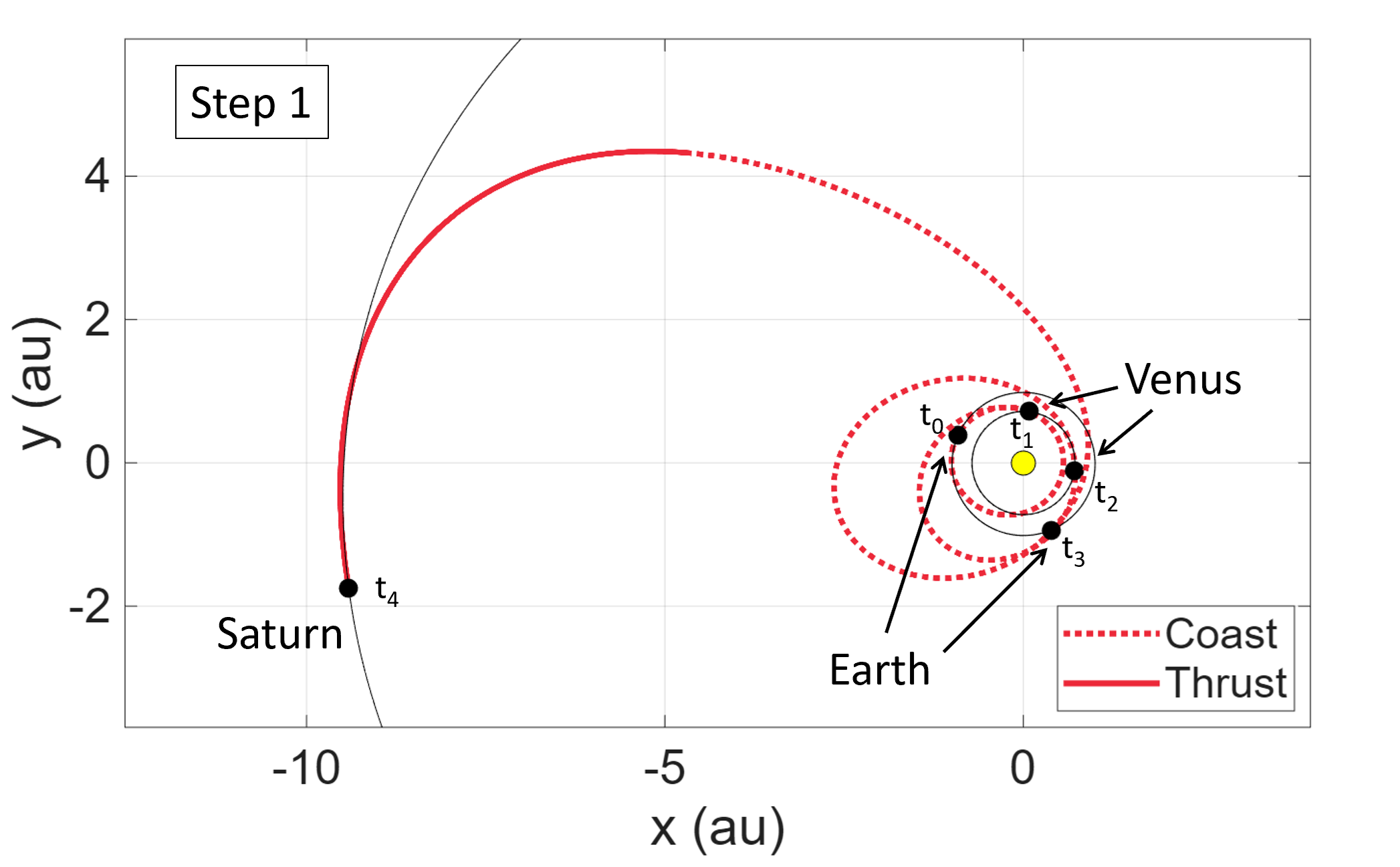}    \\ \includegraphics[width=0.8\linewidth]{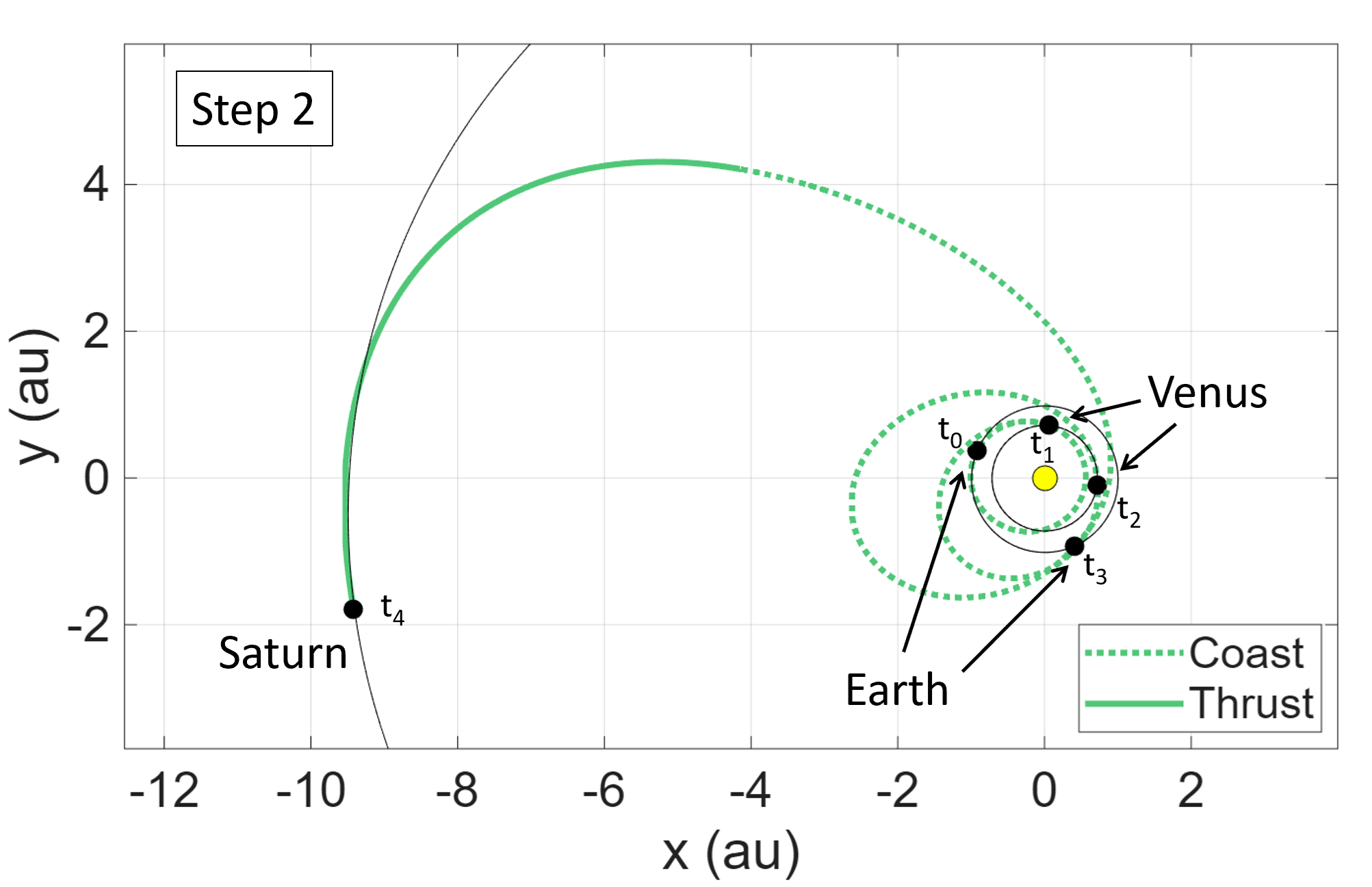}
    \caption{\centering Multi-flyby mission to Saturn: comparison between the selected  Step 1 trajectory (top) and the corresponding Step 2 solution (bottom)}
    \label{fig:Step12_Saturn}
\end{figure}

\begin{figure}[hbt!]
    \centering
    \includegraphics[width=0.80\linewidth]{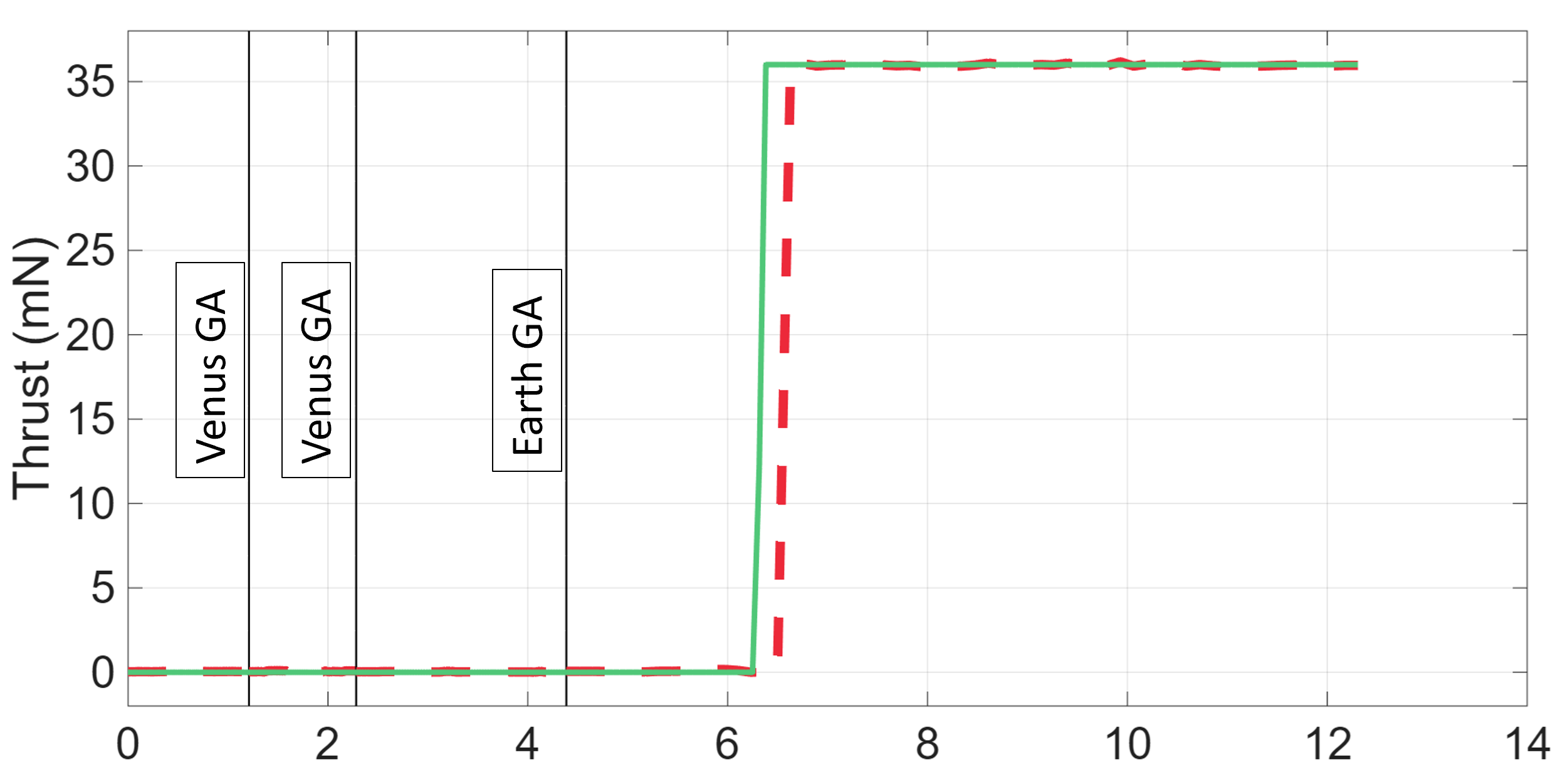}
    \includegraphics[width=0.80\linewidth]{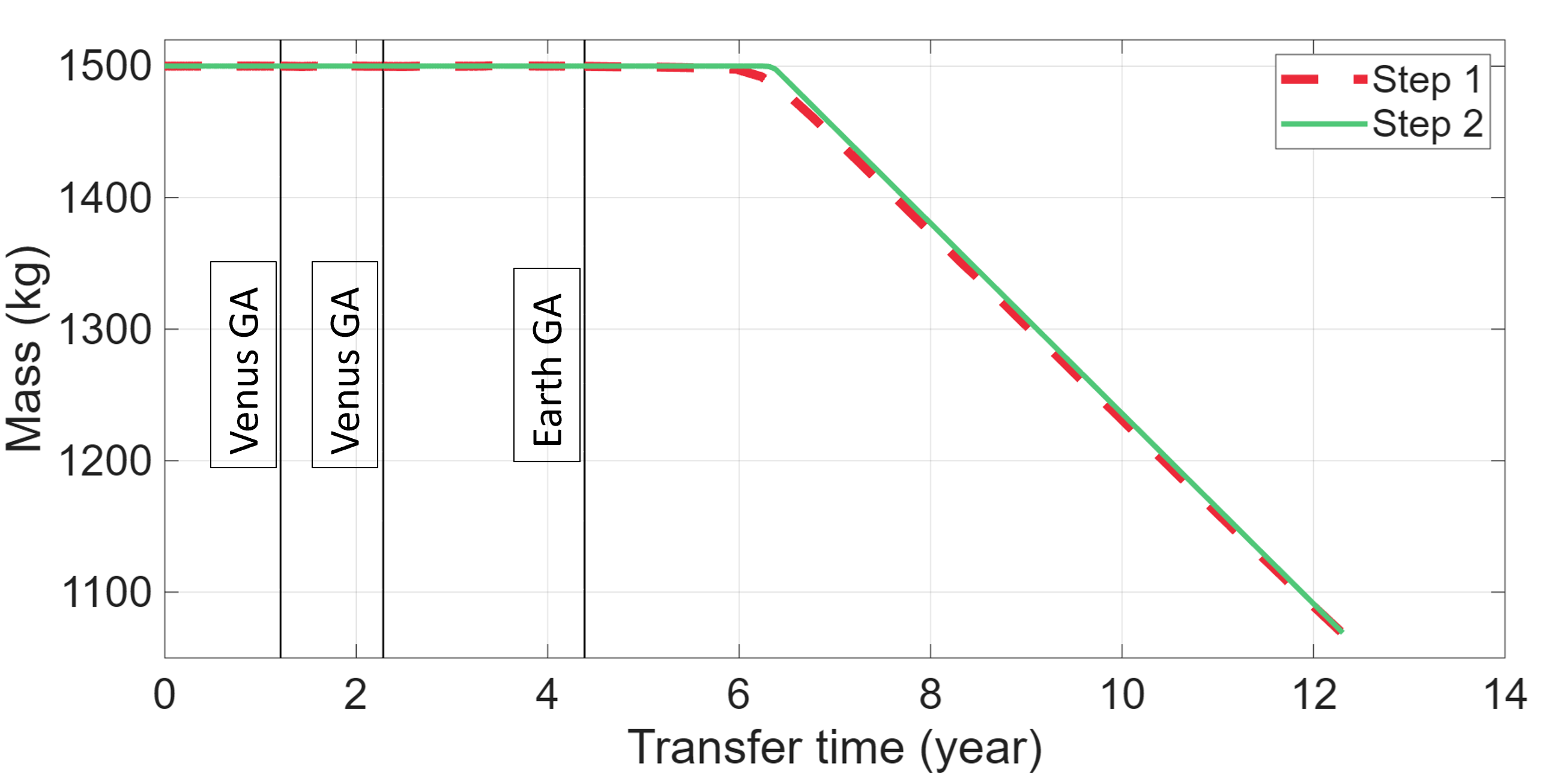}
    \caption{\centering Multi-flyby mission to Saturn: thrust level history (top) and mass evolution (bottom) of the selected Step 1 trajectory (dashed red) and the corresponding Step 2 solution (solid green)}
    \label{fig:mass_evolution_Saturn}
\end{figure}

To facilitate the comparison with the reference study, we refined the Step 1 trajectory having a similar total mission duration (12.31 years vs. 12.35 for \cite{Fantino2023}). Using grids of 80 nodes for the first three legs and 150 nodes for the final one, the NLP solver converged in 32 iterations, corresponding to 20 minutes of computation. The selected Step 1 trajectory and its higher‑fidelity Step 2 counterpart are shown in Fig.~\ref{fig:Step12_Saturn}, while Fig.~\ref{fig:mass_evolution_Saturn} illustrates the thrust and mass history. Table~\ref{tab:Sol12_comp_Saturn} provides a detailed comparison with \cite{Fantino2023}. The Step 1 and Step 2 trajectories are nearly identical, with Step 2 yielding a slightly higher final mass (the difference is below 0.1\%). The excellent agreement extends to the launch, flyby, and arrival dates, thrust on/off switching points, and GA parameters.

\begin{figure}[hbt!]
    \centering
    \includegraphics[width=0.9\linewidth]{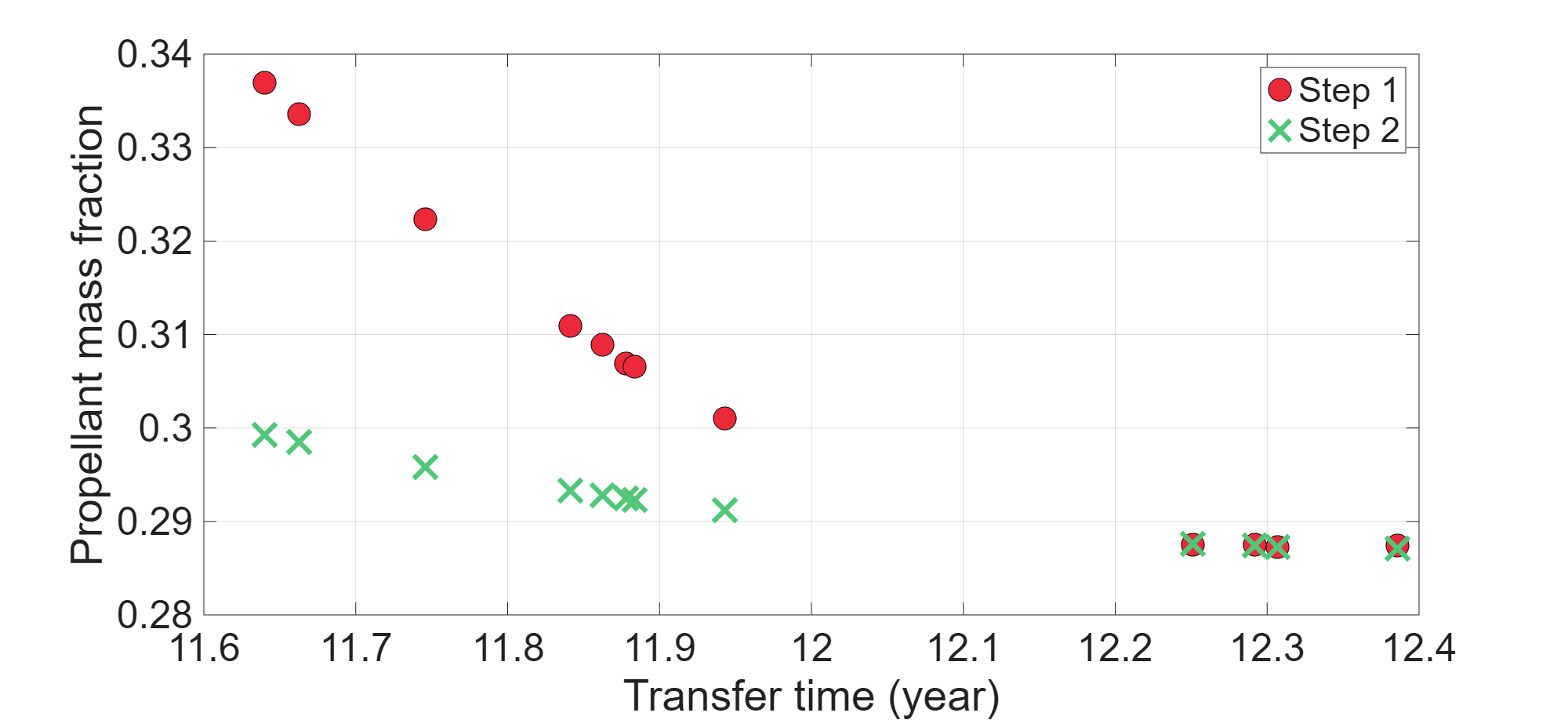}
    \caption{\centering Variation of propellant mass fraction for EVVES trajectories from Steps 1 and 2}
    \label{fig:Pareto_Step12}
\end{figure}

\begin{figure}[hbt!]
    \centering
    \includegraphics[width=0.75\linewidth]{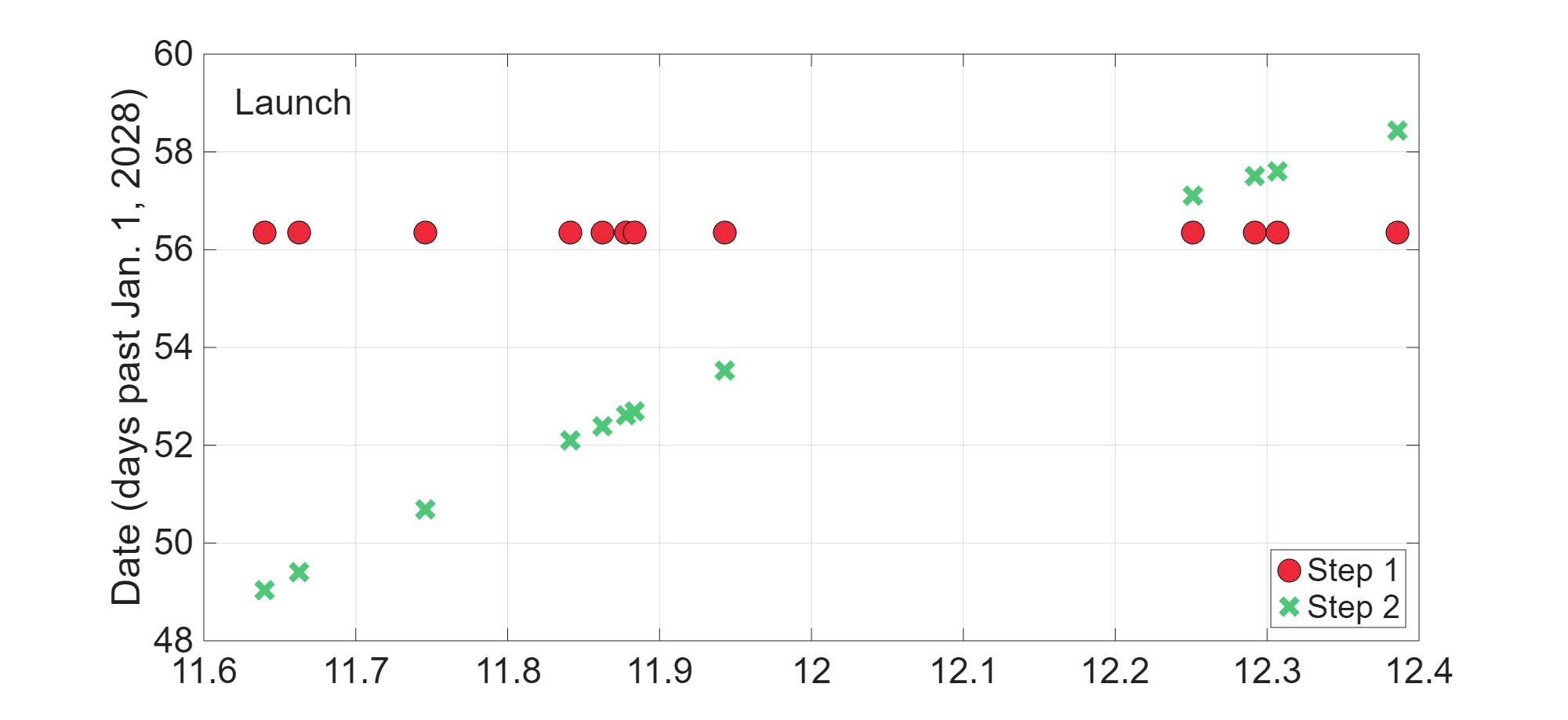}\\
    \includegraphics[width=0.75\linewidth]{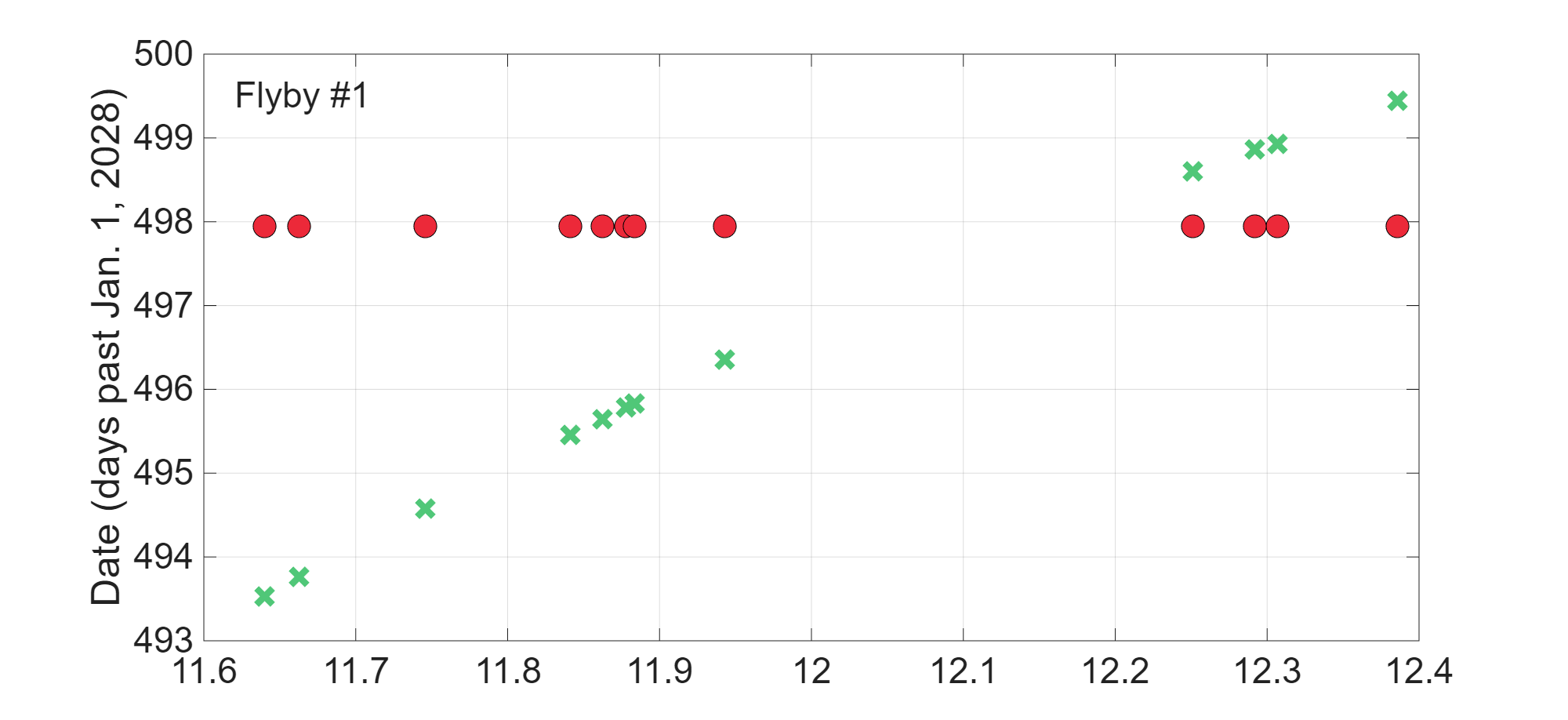}\\
    \includegraphics[width=0.75\linewidth]{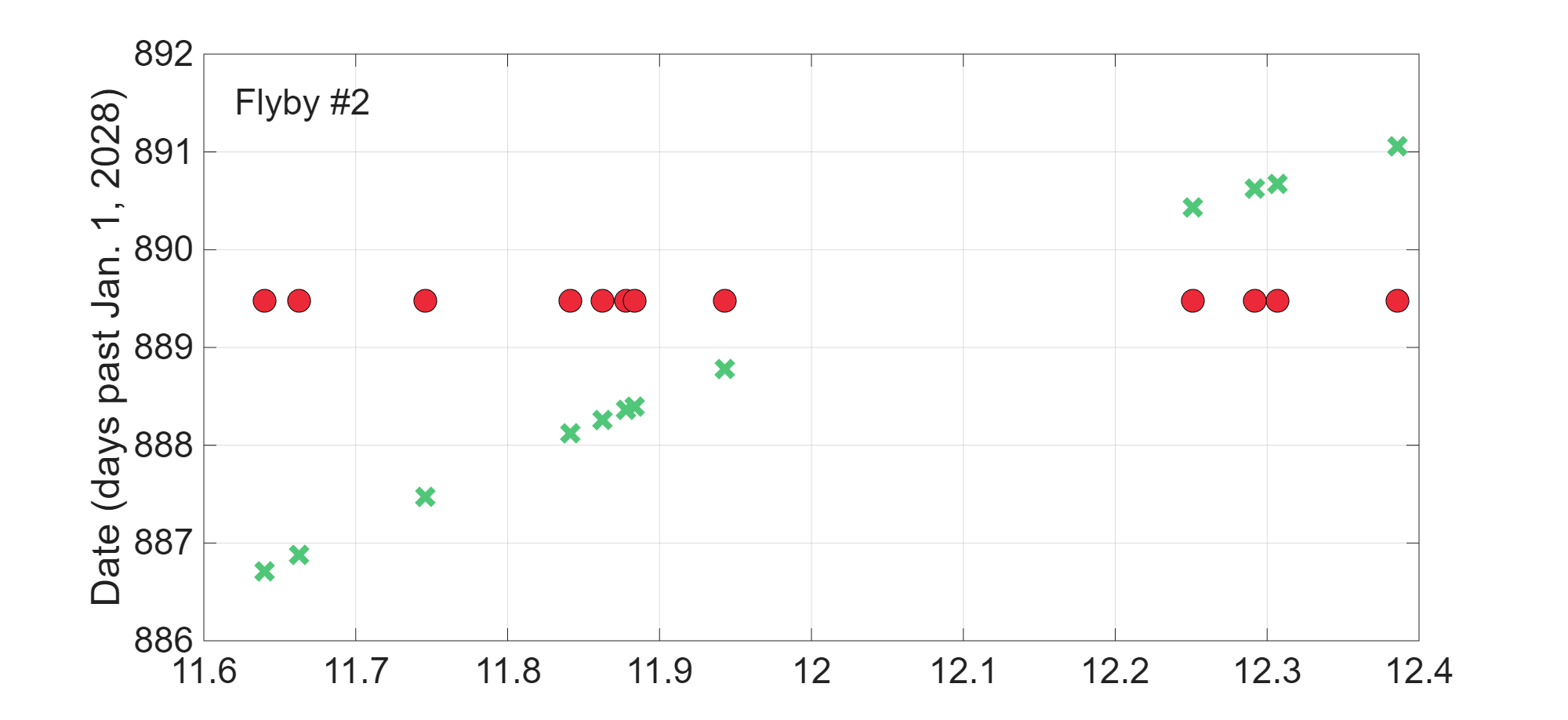}\\
    \includegraphics[width=0.75\linewidth]{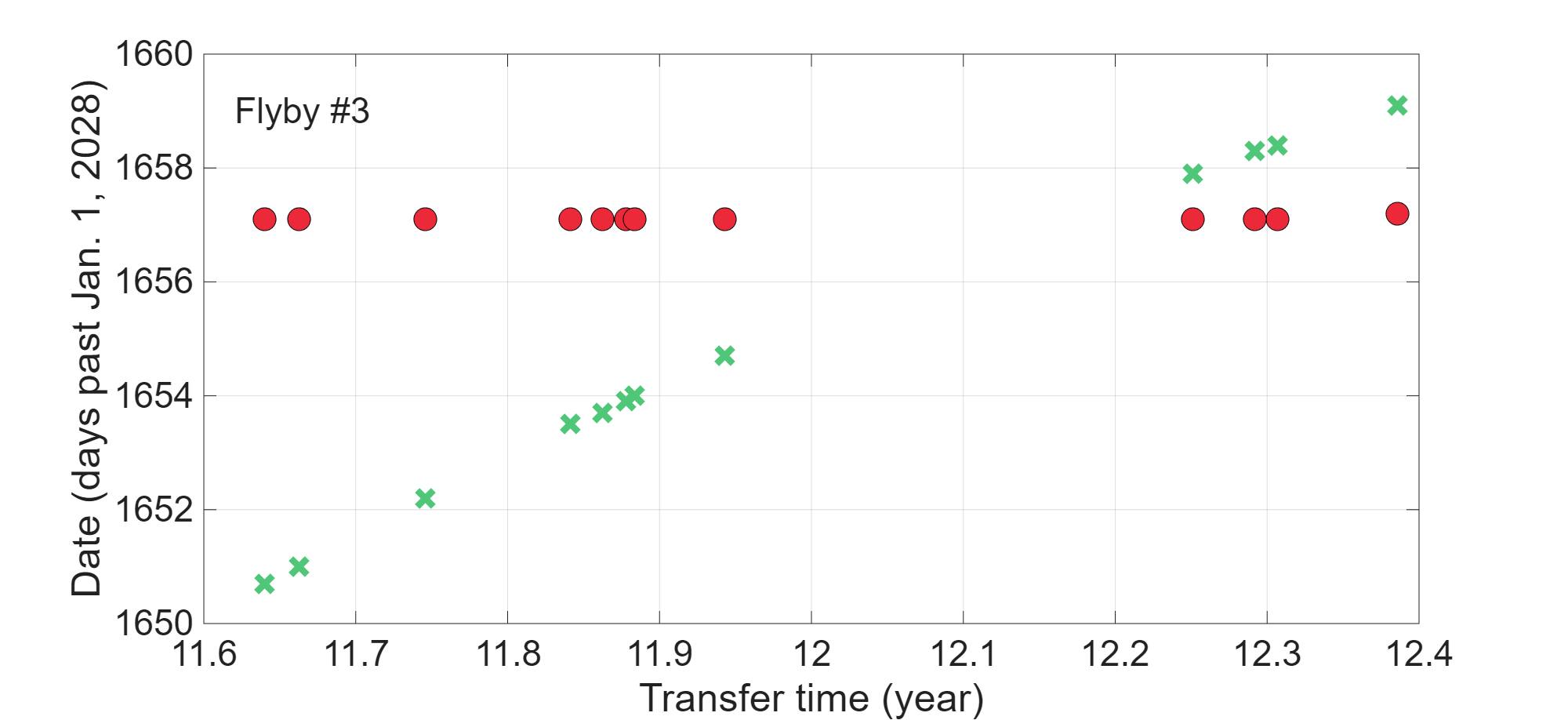}    
    \caption{\centering Launch and flyby dates for various Step 1 and 2 EVVES trajectories}
    \label{fig:dates_Step12}
\end{figure}

\begin{table}[hbt!]
\setlength{\arrayrulewidth}{0.3mm}
    \centering
    \begin{tabular}{lccc}
    \hline
       {\bf Parameter} & {\bf Step 1} &  {\bf Step} 2 & {\bf Ref. \cite{Fantino2023}} \\
        \hline \hline
        Launch: & & & \\
        Date &	25 Feb 2028 & 27 Feb 2028 & 21 Jan 2028 \\
        $v_\infty$ (km/s)	& 5.2 &	5.2 & 5.2 \\
        Mass (kg) & 1500 & 1500 & 1500 \\
        \hline
        Venus flyby \#1: & & & \\
        Date & 12 May 2029 & 13 May 2029 &  13 Nov 2029\\
        Altitude  (km)	& 2500  & 2500  &  400 \\
        $v_\infty$ (km/s) & 10.4	 & 10.4  & 9.9 \\
        Flyby $\zeta$ angle (degree)& 25.9 &  24.7 & 145.9 \\
        Mass (kg)       & 1500 & 1500 & 1494\\
        \hline
        Venus flyby \#2: & & & \\
        Date &  8 Jun 2030 & 9 Jun 2030& 5 Feb 2031\\
        Altitude  (km)	& 2300 	& 2200  &  200  \\
        $v_\infty$ (km/s) & 10.5	& 10.4  & 9.9 \\
        Flyby $\zeta$ angle (degree)&  20.9 &  21.2 &  23.1\\
        Mass (kg)       & 1500 & 1500 & 1494\\
        \hline
        Earth flyby \#1: & & & \\
        Date &  15 Jul 2032 & 16 Jul 2032 & 24 Jul 2033\\
        Altitude  (km)	& 200	 & 200  &  2100 \\
        $v_\infty$ (km/s) & 16.3	 & 16.2  & 15.2 \\
        Flyby $\zeta$ angle (degree)& 159.8	 & 178.6  &  180.0 \\
        Mass (kg)       & 1500 & 1500 & 1466\\
       \hline
        Saturn arrival: & & & \\
        Date & 14 Jun 2040 & 15 Jun 2040 & 24 May 2040\\   
        $v_\infty$ (km/s) & 1.0	 & 1.0  & 1.0 \\
        Mass (kg)      & 1068	& 1069 & 1014 \\
        \hline
        Total transfer time (year)	& 12.31	& 12.31 & 12.35 \\
        \hline
    \end{tabular}
    \caption{\centering Multi‑flyby mission to Saturn: detailed comparison between Step 1 and Step 2 solutions and the reference results of \cite{Fantino2023}}
    \label{tab:Sol12_comp_Saturn}
\end{table}
To assess the level of agreement between the two steps, we computed Step 2 solutions corresponding to all Step 1 trajectories in Fig.~\ref{fig:Pareto_Saturn} and compared their propellant mass fractions as well as launch and flyby dates. The results show a close correspondence between the two sets: the deviation in propellant mass fraction ranges from as low as 0.03\% to 12.5\% (Fig.~\ref{fig:Pareto_Step12}), while the differences in departure and flyby dates are between 1 and 7 days for all trajectories (Fig.~\ref{fig:dates_Step12}). As expected, the trajectories exhibiting the largest discrepancies in launch and arrival dates also show the largest deviations in propellant mass fraction, and vice versa. For all cases, the number of iterations required for Step 2 convergence never exceeded 72, confirming the good quality of the initial guesses.

The comparison with the solution reported in \cite{Fantino2023}, Table~\ref{tab:Sol12_comp_Saturn} shows that the new algorithm yields superior trajectories with reduced propellant consumption. The performance gap is likely attributable to the limitations of the shape‑based MOLTO‑IT tool \cite{Morante2019} used in the reference study. Notably, the original version of MOLTO‑IT produced unrealistic trajectories because the simple dynamical model violated the thrust limitations of the propulsion system. A modified version incorporating propulsion constraints \cite{Burhani2023} was able to generate feasible solutions, but required more than six hours for Step 1 and several days for Step 2. These results highlight the ability of the new algorithm to outperform shape‑based methods both in computational efficiency and in solution quality, particularly for highly-constrained multi‑flyby trajectory designs.


\section{Conclusions}
\label{sec:conclusions}
An automated algorithm for designing low-thrust interplanetary trajectories incorporating multiple gravity‑assist maneuvers is presented. The proposed methodology advances existing mission‑design tools by balancing the computational speed typical of shape-based methods with the improved accuracy provided by medium‑fidelity dynamical models. The algorithm operates through a structured two-step optimization process. The first step performs a rapid, heuristic‑based, multi-objective exploration of feasible trajectories. This stage employs a computationally efficient surrogate model derived from the Sims–Flanagan transcription, in which each interplanetary leg is optimized independently. This strategy reduces substantially the dimensionality of the original nonlinear programming problem. It enables robust convergence, even when initialized with low-quality guesses. The second step refines the preliminary solutions using a higher-fidelity dynamical model and simultaneous optimization of all trajectory segments. The first step alone can generate near-optimal solutions efficiently, even in demanding mission scenarios. It has been demonstrated designing (1) a rendezvous mission to the Ulysses spacecraft--characterized by its highly-inclined orbit--and (2) a power-constrained, multi-flyby mission to Saturn. Crucially, this approach overcomes major shortcomings of shape-based optimization, such as unreliable convergence and suboptimal solutions. At the same time, it has a lower computational complexity than other medium-fidelity algorithms \cite{Englander2015}, improving efficiency.

Finally, it is important to emphasize that the technique developed in this work is not restricted to propulsion systems with constant thrust and specific impulse. The methodology is sufficiently flexible to accommodate a broad class of thruster models. For example, solar-electric propulsion whose performance varies with heliocentric distance.

\section*{Acknowledgements}
B. M. Burhani, R. Flores, S. Swei and E. Fantino received support from grant ELLIPSE under Project ID: KU-EXT-2023-8434000533 (Abu Dhabi's Technology
Innovation Institute). M. Sanjurjo-Rivo acknowledges fund PID2020-112576GB-C22 of the Spanish Ministry of Science and Innovation.

\section*{Declarations}

\textbf{Conflict of interest} The authors declare no conflict of interest.



\end{document}